\documentclass[11pt,final]{article}
\usepackage{silence}
\usepackage{varpack}
\usepackage{tabularray}
\usepackage{placeins}
\RequirePackage{comment}
\RequirePackage[notref, notcite]{showkeys}
\makeatletter 
\gdef\@fpheader{}
\makeatother

\title{Holographic derivation of black hole emission spectra \\ below the BF bound} 

\author{Ilija Rakic}

\affiliation{%
Center for Quantum Mathematics and Physics (QMAP) \\
Department of Physics \& Astronomy, University of California, Davis, CA 95616 USA}

\emailAdd{irakic@ucdavis.edu}

\abstract{%
In AdS$_2$/CFT$_1$ holography, the emission spectrum of near-extremal black holes can be obtained using Fermi's golden rule from the thermal correlation functions of the boundary CFT$_1$.
For charged radiation, the correlators are fully determined by the conformal dimension and charge of the radiated mode.
At large enough charge, the Breitenlohner--Freedman (BF) bound is broken and the conformal dimension becomes complex, causing this prescription to fail due to the CFT$_1$ becoming non-unitary.
We propose a solution to this problem by deforming the complex CFT$_1$, which results in a unitary boundary theory with a periodic scale that reduces the conformal symmetry to discrete scale invariance.
We then compute the retarded thermal correlator and resulting spectral density of this theory and show that it correctly reproduces the black hole emission spectrum obtained from Hawking's formula.
While first-order perturbation theory is sufficient for radiation above the BF bound, we find that working to all orders is necessary below the bound.
Another property that is expected from a BF-violating theory is the appearance of instabilities.
We show that once radiative corrections are included in the retarded correlator, these instabilities vanish.
This work considers the example of a charged scalar in the Reissner--Nordstr\"om background, but the procedure is completely general and can be extended to Kerr radiation, where BF-violating modes are common.
}

\begin{document}

\maketitle


\includecomment{switchsecone}

\includecomment{switchsectwo}

\includecomment{switchsecthree}

\includecomment{switchsecfour}

\includecomment{switchsecfive}

\includecomment{switchsecsix}

\includecomment{switchsecapp}



\section{Introduction}\label{sec:intro}

One of the big achievements of AdS$_2$/CFT$_1$ holography \cite{Maldacena:1997re,Gubser:1998bc,Witten:1998qj} is its ability to reproduce the emission spectra of near-extremal back holes that have previously been found using Hawking's formula \cite{Hawking:1974,Hawking:1975}.
The holographic technique amounts to modeling the radiation in the black hole near-horizon region, which usually has an emergent AdS$_2$ factor, by a theory on the boundary of that region and then coupling it to the radiation outside of that region.
This technique first arose in the microscopic study of D-brane decay rates \cite{Dhar:1996vu,Das:1996wn,Gubser:1996xe,Gubser:1996zp,Maldacena:1996ix,Callan:1996tv} and was then extended to a more general effective theory treatment \cite{Maldacena:1997ih,Gubser:1997cm}.
More recently, it has been used to derive emission spectra at low temperatures where quantum-gravitational effects produce corrections that are not captured by Hawking's formula \cite{Bai:2023,Brown:2024,Maulik:2025,Emparan:2025a,Biggs:2025,Lin:2025,Emparan:2025b,Betzios:2025,Rakic:2025svg,Luo:2026epp,Emparan:2026glk}.

The technique fails when the AdS$_2$ Breitenlohner-Freedman (BF) \cite{Breitenlohner:1982jf} bound is violated, causing the conformal dimension of operators that describe the radiation in the dual boundary theory to go complex and the theory to lose unitarity.
This happens for electrically charged radiation emitted by a Reissner--Nordstr\"om black hole at large enough charge and for certain dominant modes with angular momentum that are emitted by the Kerr black hole.
In this work, we will extend the holographic technique to BF-violating radiation by showing that a sensible unitary theory can be defined in the near-horizon region.
We will then calculate its observables and show that they correctly reproduce the known spectra obtained earlier via Hawking's formula.
The main goal for this work is to develop a near-horizon boundary description of emission below the BF bound, which we hope to extend in future work to the low-temperature regime considered in \cite{Bai:2023,Brown:2024,Maulik:2025,Emparan:2025a,Biggs:2025,Lin:2025,Emparan:2025b,Betzios:2025,Rakic:2025svg,Luo:2026epp,Emparan:2026glk}.

Although we will primarily focus on charged scalar emission by the Reissner--Nordstr\"om black hole in this work, our technique applies equally to any near-extremal black hole emitting BF-violating radiation.
Specifically the BF-violating modes of Kerr will be discussed at the end.

\subsubsection*{4D emission spectra}

Before we turn to the holographic derivation of emission spectra, let us give a brief overview of the spectra found using previous techniques, to show what it is we are trying to reproduce with the holographic calculation.
The black hole emission spectrum is calculated using Hawking's formula
\begin{equation}
    \frac{d^2 \langle N \rangle}{d\omega \, dt} =
    \frac{1}{2 \pi} \,
    \frac{\mathcal{T}}
    {e^{(\omega-\omega_\text{c})/T}-1} \, ,
\end{equation}
where $\omega$ is the frequency of the mode being radiated, $\omega_\text{c}$ is the superradiant threshold\footnote{Frequencies below this threshold exhibit the phenomenon of superradiance \cite{Zeldovich:1971ffh,Zeldovich:1972zqp,Unruh:1974bw,Hansen:1980nc,MANOGUE1988261,Brito:2015}, where emission persists to zero temperature. Superradiance will not play an important role in this work.} frequency, and $T$ is the black hole temperature. The greybody factor or transmission coefficient $\mathcal{T}$ is found by solving the wave equation in the full 4D black hole background.
Given that the wave equation cannot be solved exactly in all of spacetime, the technique used to solve the wave equation is to split spacetime into a near-horizon and far region in each of which the wave equation can be solved, and then to match the solutions in their region of overlap.

The overall shape of the spectrum strongly depends on whether the emitted mode satisfies the Breitenlohner-Freedman bound, which arises as part of the solution to the near-horizon equation.
For charged radiation, it is given by
\begin{equation}\label{eq:1.2}
    \tfrac{1}{4} + \ell (\ell + 1) +
    m^2 r_+^2 -
    e^2 Q^2 > 0 \, ,    
\end{equation}
where $\ell$ is the azimuthal quantum number, $m$ is the mass, $e$ is the particle charge and $Q$ and $r_+$ are the black hole charge and horizon radius.
To write the spectra, we use the following functions of the mode frequency $\omega$
\begin{equation}\label{eq:1.3}
    F = \frac{\omega - \omega_\text{c}}{4 \pi T} \, ,
    \qquad
    k = \sqrt{\omega^2 - m^2} \, .
\end{equation}
When the BF bound is satisfied, the emission spectrum of the $(\ell, m_\ell)$ mode is found to be
\begin{equation}\label{eq:1.4}
    \frac{d^2 \langle N \rangle}{d\omega \, dt} =
    \mathcal{N} \,
    (r_+ k)^{2 \nu} \,
    (r_+ T)^{2 \nu} \,
    \frac{\left| \Gamma( \frac{1}{2} +
    \nu - 2iF + i eQ) \right|^2 }
    { \ \left| 1 +
    e^{i \psi} \,
    (r_+ k)^{2 \nu} \,
    \left ( \frac{T}{\omega_*} \right)^{2 \nu}
    \frac{\Gamma(\frac{1}{2}+ \nu - 2iF + i eQ)}
    {\Gamma(\frac{1}{2}- \nu - 2iF + i eQ)} \right|^2 } \,
    e^{- 2 \pi F} \, ,
\end{equation}
where the constants $\mathcal{N}$, $\psi$ and the scale $\omega_*$ can be found in subsection \ref{ss:spa}, and $\nu$ is given by the square root of \eqref{eq:1.2}.
When the BF bound is violated, the following spectrum is found
\begin{equation}\label{eq:1.5}
    \frac{d^2 \langle N \rangle}{d\omega \, dt} =
    \mathcal{N} \,
    \frac{\left| \Gamma( \frac{1}{2} +
    i\lambda-2iF+ieQ) \right|^2}
    { \ \left|  
    1 +
    |\zeta| \,
    (r_+ k)^{2 i \lambda} \,
    \left( \frac{T}{\omega_*} \right)^{2 i \lambda} \,
    \frac{\Gamma(\frac{1}{2}+ i\lambda - 2iF + ieQ)}
    {\Gamma(\frac{1}{2} - i\lambda - 2iF + ieQ)}
    \right|^2} \,
    e^{- 2 \pi F} \, .
\end{equation}
where the constants $\mathcal{N}$, $|\zeta|$ and the scale $\omega_*$ can be found in subsection \ref{ss:spb}, and $\lambda$ is given by the square root of the negative of \eqref{eq:1.2}.
This replacement of $\nu \to i \lambda$ is what is mainly responsible for the differences in these spectra\footnote{The near-far matching technique was first used by \cite{Starobinskii:1973a,Starobinskii:1973b} to solve the wave equation in the Kerr background and then by \cite{Gibbons:1975} in the Reissner--Nordstr\"om background.
The former derived equations \eqref{eq:1.4} and \eqref{eq:1.5} (or rather the reflection and transmission coefficients) for extremal Kerr, which was then extended to near-extremal Kerr by \cite{Teukolsky:1973,Press:1973,Teukolsky:1974}.
\cite{Gibbons:1975} also derived the large-charge limit of equation \eqref{eq:1.5} using a different technique, WKB theory.}.

Equation \eqref{eq:1.4} is usually written without the extra denominator term, which can be dropped as a result of near-extremality, i.e., the black hole temperature being small.
Notice that when $\nu < \frac{1}{2}$, this term produces a subleading correction that is smaller than the next term in the low-temperature expansion $(r_+ T)^2$ and thus it is consistent to keep it on its own.
In this work, it will be kept to give a more parallel treatment of the spectrum on the two sides of the BF bound.
Furthermore, notice that the analogous term in equation \eqref{eq:1.5} cannot be dropped at low temperature due to its power being imaginary.
Finally, let us point out the interesting feature that this spectrum is log-periodic in the scale $\omega_*$ mode by mode.

\subsubsection*{Holographic derivation of emission spectra}

Let us first discuss how the holographic technique works and why it fails for BF-violating radiation.
As we said, the full spacetime can be split into a near-horizon and a far region.
In the near region, if the black hole is near-extremal, an AdS$_2$ spacetime emerges which either factorizes from the remaining dimensions, or they are fibered over it.
The field can then be dimensionally reduced over the compact dimensions, causing each of its modes to become a field in the remaining AdS$_2$ factor.
Through the AdS/CFT correspondence, the dynamics of each mode has a dual description in terms of a CFT$_1$ that lives on the boundary of the near region.
In the far region, the field continues to be described by the higher-dimensional quantum field theory in the curved black hole background.
Thus, the black hole-radiation system can be thought of as factorizing into a subsystem of the near-horizon modes described by the boundary CFT$_1$ and a subsystem of the far modes.
The coupling between these two subsystems is provided by the standard holographic coupling between a CFT$_1$ operator and a source provided by the outside far field evaluated at the boundary between the near and far regions\footnote{The source is usually taken to be an auxiliary classical field used to define a generating functional in the holographic dictionary and to compute CFT correlation functions, but here it is taken to be a proper quantum field operator physically originating from the far field on the outside of the AdS$_2$ region.}.
Note that the 4D wave equation technique also splits up the spacetime into near and far, but this is only done to find the classical solutions to the equation, which are then used to build a quantum field theory in the full spacetime.
In contrast, the holographic technique defines a full quantum theory in the near-horizon spacetime, which it then couples to the outside theory.

In this setup, the process of Hawking emission consists of the near-horizon boundary theory transitioning from a higher energy state to a lower one by spontaneously emitting quanta of the far field into the asymptotic vacuum.
The transition rate for this process can be computed using standard first-order perturbation theory in the form of Fermi's golden rule.
Since our boundary theory starts in a thermal state, the thermal version of this rate is needed.
This is given by
\begin{equation}\label{eq:1.6}
    \frac{d\Gamma}{d\omega}  =
    \frac{1}{2 \pi} \,
    \frac
    {\rho_\text{bnd} \, \rho_\text{rad}}
    {e^{(\omega - \omega_\text{c}) / T} - 1} \, ,
\end{equation}
where $\rho_\text{bnd}$ is the thermal spectral density (or spectral function) of the boundary system and $\rho_\text{rad}$ is the vacuum spectral density of the far-field radiation system, both of which can be computed from a retarded two-point correlation function.

To better understand what assumptions underlie this technique, let us analyze the boundary behavior of our AdS$_2$ fields.
Above the BF bound, the asymptotic behavior of the field near the boundary consists of two terms, usually referred to as the growing and decaying mode, with a power-law radial dependence, which in standard coordinates have powers equal to $\frac{1}{2} + \nu$ and $\frac{1}{2} - \nu$.
If the theory in AdS$_2$ is defined with the coefficient of the growing mode set to zero, a well-defined dynamical system in obtained, as there is no leaking of initial data through the time-like AdS$_2$ boundary.
After quantization, this yields a unitary theory and the coefficient of the decaying mode can be identified with an operator that lives in the dual boundary theory.
In this case, that theory is a CFT$_1$ and the operator has scaling dimension given by $\Delta = \frac{1}{2} + \nu$.
More generally, if the coefficient of the growing mode is taken to be non-zero, but fixed, again a unitary theory is found.
In this case, that coefficient is identified with a non-dynamical source in the boundary theory.
This is the standard holographic prescription for defining a boundary theory.
It is important to emphasize that this prescription rests on the existence of a clear separation of the field behavior at the AdS$_2$ boundary.

When the AdS$_2$ region is a part of a larger spacetime with no classical source present, one could ask whether there is a physical explanation for why the growing mode coefficient can be set to zero.
It turns out that above the BF bound the growing mode coefficient relative to the decaying one is strongly suppressed in $r_+ T$ and as such it can consistently be set to zero.
Given that we know that some energy does get transferred between the near and far regions, manifesting itself as Hawking radiation, the coupling that mediates the interaction between these two systems must be small.
This is known as the decoupling limit, and we will take it to say that the near-horizon system can be treated to leading order as a closed system that is weakly coupled to the outside.
This is what allows the use of first-order perturbation theory for calculating the emission rate.

Once the CFT$_1$ has been defined, its correlators and spectral function can be calculated and are fully fixed by symmetry and the conformal dimension of the operator $\Delta$.
The spectral function can then be plugged into the golden rule \eqref{eq:1.6}, which results in the leading order in $r_+ T$ term of the emission rate above the BF bound \eqref{eq:1.4}, as shown by \cite{Maldacena:1997ih,Gubser:1997cm}\footnote{See also \cite{Chen:2012,Chen:2016} for Reissner--Nordstr\"om radiation specifically and the references in Section \ref{sec:disc} for a discussion of holographic derivation of emission via Kerr/CFT}.

\subsubsection*{Holography below the BF bound}

There are two reasons why the holographic technique fails below the BF bound.
First, once the replacement $\nu \to i \lambda$ is made, the powers of the two terms in the field asymptotics near the AdS$_2$ boundary become complex.
As a result, neither one dominates, and the holographic prescription does not have a unique split into boundary operator versus source.
Furthermore, since both solutions are oscillatory, if one coefficient were taken to be fixed as before, the other one would still transmit waves into or out of the near region, making the system open and thus non-unitary.
Even if one does define a unitary near-horizon theory, a second obstacle is presented by the question of whether the coupling between the near- and far regions can be treated as small.
Note that the emission spectrum above the BF bound \eqref{eq:1.4} is proportional to a power of $r_+ T$, which can be thought of as the coupling in that case.
Below the BF bound, that term is absent in equation \eqref{eq:1.5}.

Our proposal for solving these problems consists of the following two steps.
First, we define the near-horizon theory by imposing a boundary condition that does not fix one of the two terms in the field asymptotics at the AdS$_2$ boundary but a linear combination, which physically corresponds to no transmission through this boundary.
This combination is identified as the boundary source, while the remaining linear combination, found through the holographic dictionary \cite{Aharony:2001pa,Witten:2001ua,Berkooz:2002ug}, is identified with a boundary operator.
As a result, a unitary theory is obtained on the boundary of AdS$_2$.
The fact that the boundary condition mixes coefficients with different scaling dimensions implies that this linear combination involves a scale.
Therefore, the obtained theory cannot be a theory with conformal symmetry, but it turns out that it does have discrete scale invariance.
Once an operator and source are identified, we use the holographic dictionary to define the retarded two-point correlation function, which we then calculate using the Son--Starinets prescription \cite{Son:2002sd}.
From it, we find the following spectral density of this theory
\begin{equation}\label{eq:1.7}
    \rho_\theta =
    \mathcal{N}_1 \,
    \frac{| \Gamma( \frac{1}{2} +
    i\lambda-2iF+ieQ) |^2}
    { \ \left|
    1 +
    |\zeta_1| \,
    e^{i \theta} \,
    T^{2 i \lambda} \,
    \frac{\Gamma(\frac{1}{2}+ i\lambda - 2iF + ieQ)}
    {\Gamma(\frac{1}{2} - i\lambda - 2iF + ieQ)}
    \right|^2} \,
    \sinh 2 \pi F \, ,
\end{equation}
where $F$ is the frequency ratio given in equation \eqref{eq:1.3}.
$\mathcal{N}_1$ and $|\zeta_1|$ can be found in subsection \ref{ss:spb}.
$e^{i \theta}$ is the scale that we mentioned earlier emerges from the boundary condition and defines the boundary theory.
Notice that it can be thought of as a scale raised to an imaginary power.
As a result, this spectral density is invariant under discrete rescaling of that scale, reflecting the scale invariance of the underlying theory.

Correlators below the BF bound have been discussed in \cite{Liu:2009dm,Faulkner:2009wj} (see \cite{Faulkner:2011tm,Iqbal:2011ae} for a review).
See specifically Appendix D of \cite{Faulkner:2009wj}, where the correlators can be thought of as arising from a boundary theory where one coefficient in the field asymptotic behavior is fixed, which results in non-unitary expressions below the BF bound.
This amounts to defining what is called a complex-CFT \cite{Gorbenko:2018dtm}, one where the operator has a scaling dimension that is complex $\Delta = \frac{1}{2} + i \lambda$.
A discussion of AdS$_2$/CFT$_1$ holography can also be found in \cite{Anninos:2019oka}, where most of the analysis was performed in global AdS$_2$, which differs from what will be done in this work.

The boundary condition that we imposed to define our unitary theory in the near-horizon region was done so ``by hand", i.e., there is nothing in the physics of this problem that causes the near- and far regions to decouple and only interact weakly as before.
As a result, we should not expect the coupling between them to be small and first-order perturbation theory to be sufficient.
Indeed, plugging the spectral density \eqref{eq:1.7} we found into Fermi's rule \eqref{eq:1.6} and making the identification $e^{i \theta} \leftrightarrow \omega_*^{- 2 i \lambda} $ does not reproduce the spectrum below the BF bound \eqref{eq:1.5} for any choice of radiation density - although the overall structure is right, the constants $|\zeta|$ and $|\zeta_1|$ in their denominators do not agree.

This brings us to the second step of our proposal - the perturbation series must be resummed.
Due to the simple structure of the holographic interaction Hamiltonian (operator times source), this can be done exactly.
Note that the correction we are after, the missing factor in the denominator of \eqref{eq:1.7}, is exactly of the form of a self-energy that results from a perturbative resummation of a two-point function.
Once the resummation is performed, a dressed boundary spectral density is obtained where the denominator from equation \eqref{eq:1.7} receives an additional factor $\eta$ which comes from the far-field radiation system.
This same factor $\eta$ determines the far-field spectral density $\rho_\text{rad}$.
Once these two densities are combined through the golden rule \eqref{eq:1.6}, the following thermal transition rate below the BF bound is found
\begin{equation}\label{eq:1.9}
    \frac{d\Gamma}{d\omega} =
    \mathcal{N}_1 \,
    \frac{1 - |\eta|^2}{4 \pi \lambda} \,
    \frac{| \Gamma( \frac{1}{2} +
    i\lambda-2iF+ieQ) |^2}
    { \ \left|
    1 +
    |\zeta_1| \,
    \eta \,
    e^{i \theta} \,
    T^{2 i \lambda} \,
    \frac{\Gamma(\frac{1}{2}+ i\lambda - 2iF + ieQ)}
    {\Gamma(\frac{1}{2} - i\lambda - 2iF + ieQ)}
    \right|^2} \,
    e^{- 2 \pi F} \, .
\end{equation}
Notice that the radiation factor $\eta$ determines both the prefactor and the correction in the denominator.
Therefore, choosing one fixes the other.
We show that a unique choice of $\eta$ gives the exact values for both of these factors needed to match the 4D emission spectrum below the BF bound \eqref{eq:1.5}\footnote{We also show that unlike above the BF bound, the normalization of the operator in the boundary theory cannot be changed. As a result, the prefactor in equation \eqref{eq:1.9} is fully determined by $\eta$.}.
This is our main result; a unitary boundary theory below the BF bound with the spectral density \eqref{eq:1.7} that correctly reproduces the Hawking emission spectrum once the perturbation series is resummed, giving the correct radiative corrections to the density.

One more feature that is expected below the BF bound is the appearance of instabilities.
One way this manifests itself is through the appearance of poles in the upper-half frequency plane of the retarded two-point correlator.
We find that such frequencies are present in the correlator of the theory defined here.
We then show that once the perturbation series is resummed and the $\eta$-corrected dressed correlator is found, these unstable complex frequencies are removed from the upper half plane.
As a result, the dressed spectral density that is calculated from this correlator, which enters the physical transition rate used to reproduce the full emission spectrum, does not have any instabilities.

\textbf{A deformed theory above the BF bound.}
Let us mention for completeness that all of the emission spectrum above the BF bound \eqref{eq:1.4}, i.e. beyond its leading order in $r_+ T$ term, can also be holographically derived.
When $\nu < \frac{1}{2}$, but still above the BF bound, both pieces of the AdS$_2$ field boundary behavior become decaying.
As a result, there is no clear split into boundary operator versus source and thus the same principle we applied below the BF bound can be followed.
A unitary boundary theory can be defined by imposing a boundary condition that has no transmission through the boundary.
This boundary condition is a linear combination of the two decaying modes, which introduces a scale $g$.
This results in a boundary theory that can be understood as a double-trace deformation with coupling $g$ of the CFT with the operator of conformal dimension $\Delta = \frac{1}{2} + \nu$ \cite{Aharony:2001pa,Witten:2001ua,Berkooz:2002ug}.
The correlator and spectral density of this theory are calculated.
Finally, the perturbation series is resummed, giving a dressed density that can then be plugged into the golden rule.
This results in the full equation \eqref{eq:1.4} to be reproduced.

\textbf{Renormalization group interpretation.} The analogy between the boundary theories above and below the BF bound is further nicely illustrated in the space of couplings.
Above the BF bound, there is a CFT with an operator with scaling dimension $\Delta = \frac{1}{2} + \nu$.
This CFT can be thought of as an IR fixed point.
If the lowest irrelevant deformation with coupling constant $g$ is turned on, we get the deformed $g$ theory.
If we move up the renormalization-group flow of this coupling, we would reach the UV CFT, which happens to be obtained by fixing to opposite mode of what gave the IR CFT (this is known as alternative quantization \cite{Klebanov:1999tb}).
As $\nu$ is lowered, the two fixed points approach each other in the space of couplings.
Once the BF bound is saturated and crossed, the fixed points collide and cross into the complex space \cite{Kaplan:2009kr}, becoming a complex CFT from \cite{Gorbenko:2018dtm}.
The $\theta$ theory we defined is not connected to a fixed point, instead the coupling sits on a circle.
In this case, the RG flow moves the coupling along this circle, which is where the discrete scale invariance of this theory originates.
Unlike the theories above the bound, this theory cannot be thought of as a deformation of a leading-order theory, and thus there is no notion of a small coupling which would allow for a perturbative treatment.

\subsubsection*{Overview}

%
%
In Section \ref{sec:es4D}, we present the emission spectra both above and below the BF bound.
The wave equation is solved in \ref{appss:sol}.
The transmission coefficient is found in \ref{appss:transm}, from which these spectra are then derived.

In Section \ref{sec:bndtha}, we define the boundary theories above the BF bound and calculate their retarded correlation and spectral functions.
In subsections \ref{ss:thAdS2} and \ref{ss:holdic}, we lay out the general framework for defining a theory in the AdS$_2$ bulk and from it a boundary theory.
This mainly consists of imposing a boundary condition at the AdS$_2$ boundary such that no inner product flux leaks through it, giving a unitary theory.
A generalized free field boundary theory is then defined by taking the limit of the bulk field operator to the boundary and stripping off any radial dependence.
Then, a renormalized on-shell action is found that corresponds to the chosen AdS$_2$ boundary condition.
Through the holographic dictionary, this defines a choice of boundary source versus operator (response).
Once these are identified, the retarded correlator and spectral function can be determined using the Son--Starinets prescription.

In \ref{ss:stq}, we fix what is usually the growing mode at the AdS$_2$ boundary.
This is known as standard quantization.
It leads to a the standard boundary CFT with an operator with scaling dimension $\Delta = \frac{1}{2} + \nu$.
In \ref{ss:deform}, we fix a linear combination of the two modes at the boundary.
This leads to the boundary theory that is an irrelevant double-trace deformation of the one obtained by standard quantization.
For both of these theories, we calculate the correlator and spectral function.

In Section \ref{sec:bndthb}, the same procedure is extended below the BF bound.
In \ref{ss:thdef}, we use the vanishing flux condition to find a boundary condition, which we impose to define the bulk and boundary theories.
This condition then determines the choice of source and response through the holographic dictionary.
In \ref{ss:corr}, we calculate the corresponding correlator and spectral function.
In \ref{ss:inst}, we find the instabilities and show how they vanish once the dressed correlator is considered.

In Section \ref{sec:eshol}, we compute the thermal transition rates using perturbation theory and show that they reproduce the emission spectra found using Hawking's formula.
In \ref{ss:gold}, we show how the thermal transition rate is obtained from the vacuum version of the golden rule.
We then use the standard quantization spectral density to derive the leading-order $r_+ T$ correction to the emission spectrum above the BF bound.
In \ref{ss:resuma}, we show how the perturbation series is resummed giving the standard self-energy correction in the denominator of the correlator and spectral density.
We then use the $g$-deformed boundary theory spectral density, find the radiative corrections from resumming the perturbation series, and show that it reproduces the subleading corrections to the spectrum above the BF bound.
In \ref{ss:resumb}, we use the $\theta$ boundary theory spectral function, find the radiative correction, and show that it reproduces the full spectrum below the BF bound.

In Section \ref{sec:disc}, we discuss how this procedure can be extended to Kerr radiation.
We then end with a discussion of some future work.

\section{Emission spectrum from 4D}\label{sec:es4D}

We start with the emission spectra determined using Hawking's formula, i.e., from a four-dimensional analysis which consists of solving the wave equation and calculating the greybody factor.

\subsection{Reissner--Nordstr\"om spacetime}\label{ss:RN}

The Reissner--Nordstr\"om spacetime describes a charged black hole with mass $M$ and charge $Q$. It consists of a metric and a vector potential. The metric is given by
\begin{equation}
    ds^2_{\text{}} =
    -f \, dt^2 +
    \frac{dr^2}{f} +
    r^2 \, d\Omega^2_2 \, ,
    \qquad
    f = 1 - \frac{2 G M}{r} + \frac{G Q^2}{r^2}
    \, .
\end{equation}
The roots of $f$ gives the inner and outer horizon radii $r_\pm$ as follows
\begin{equation}
    f = \frac{(r-r_+) (r-r_-)}{r^2} \, ,
    \qquad
    r_\pm = G M \pm \sqrt{G^2M^2-GQ^2} \, .
\end{equation}
We will also use the following notation
\begin{equation}
    \delta r = r_+ - r_- \, .
\end{equation}
The vector potential is given by
\begin{equation}
    A_\mu \, dx^\mu =
    A_t \, dt \, ,
    \qquad
    A_t =
    - Q \left(
    \frac{1}{r} -
    \frac{1}{r_+}
    \right)
    \, .
\end{equation}
The constant piece comes from a choice of gauge which sets the potential to zero at the outer horizon.

The thermodynamic description of the black hole is obtained by using variables such as the temperature and potential, which are given by
\begin{equation}\label{eq:2.5}
    \begin{split}
        T & =
        \frac{r_+-r_-}{4 \pi r_+^2} \, ,
        \\
        \mu & =
        A_t(\infty) - A_t(r_+) =
        \frac{Q}{r_+} \, .
    \end{split}
\end{equation}

A near-extremal black hole has a mass that is close to its extremal limit $M \gtrsim \frac{Q}{\sqrt{G}} $. This translate to the inner and outer horizon being close $ \delta r \ll r_+$, or to a low temperature $r_+ T \ll 1$.
We will find it useful to have the following parameters expanded to next-to-leading order in temperature
\begin{equation}
    \begin{split}
        M & = \frac{Q}{\sqrt{G}} +
        2 \pi^2 G^{\frac{3}{2}} Q^3 T^2 \, ,
        \\
        r_\pm & = \sqrt{G} Q \pm 2 \pi G Q^2 T \, ,
        \\
        \mu & = \frac{1}{\sqrt{G}} - 2 \pi Q T \, .
    \end{split}
\end{equation}
Going forward, we will set $G=1$.

\subsection{Charged scalar wave equation}\label{ss:weq}


%
A scalar field $\Phi$ with mass $m$ and charge $e$ in the Reissner--Nordstr\"om spacetime satisfies the following wave equation
\begin{equation}
    \left( D_\mu \, D^\mu -
    m^2 \, \right) \Phi =
    0 \, ,
    \qquad
    D_\mu =
    \nabla_\mu - i e A_\mu \, .
\end{equation}
We will consider solutions to this equation that take the following form
\begin{equation}\label{eq:2.8}
    \Phi(t,r,\theta,\phi) =
    e^{- i (\omega - \omega_\text{c} ) t} \,
    R_{\omega \ell}(r) \,
    Y_{\ell m_\ell}(\theta,\phi) \, ,
    \qquad
    \omega_\text{c} =
    \frac{eQ}{r_+} \, .
\end{equation}
In this equation, $\omega$ is the frequency at flat-space infinity and $\omega_\text{c}$ is referred to as the superradiant critical or threshold frequency.
%
We will also use $k$ for the standard wavenumber at asymptotic infinity
\begin{equation}
    k = \sqrt{\omega^2 - m^2} \, .
\end{equation}
%
%
The functions $R_{\omega \ell}$ satisfy the radial equation, which can be found in \ref{appss:sol} (see equation \eqref{eq:A.3}).
$Y_{\ell m_\ell}$ are the standard spherical harmonics with angular momentum numbers $(\ell, m_\ell)$.

The radial equation can be put into Schrodinger form
\begin{equation}\label{eq:2.10}
    \frac{d^2 \psi}{dr_*^2} +
    V_\text{e} \, \psi =
    0 \, ,
\end{equation}
using the following transformations
\begin{equation}\label{eq:2.11}
    dr_* = \frac{dr}{f} \, ,
    \qquad
    \psi = \frac{R}{r} \, .
\end{equation}
The coordinate $r_*$ is known as the tortoise coordinate and its range consists of $r_* \in (-\infty,+\infty)$.
The effective potential in \eqref{eq:2.10} is given by
\begin{equation}
    V_\text{e} =
    \left( \omega  - \frac{eQ}{r} \right)^2 -
    f \left( \frac{\ell(\ell+1)}{r^2} +
    m^2 +
    \frac{f'}{r} \right) \, .
\end{equation}

The radial equation has two independent solutions in each $(\omega, \ell, m_\ell)$ sector with $\omega \in (-\infty,-m] \cup [m , \infty) $.
One complete set of solutions to the full wave equation consists of the up and in solutions defined by the following radial asymptotics\footnote{%
One can check that the wave numbers at the two ends of the radial interval are given by
\begin{equation}
    \begin{split}
        V_\text{e} & \,(r_*\rightarrow-\infty) =
        \left(\omega-\omega_\text{c}\right)^2 \, ,
        \\
        V_\text{e} & \,(r_*\rightarrow+\infty) =
        \omega^2 - m^2 \, .
    \end{split}
\end{equation}
This sign in these equations is determined by requiring that the mode have positive group velocity \cite{MANOGUE1988261}.
}
\begin{equation}\label{eq:2.14}
    \begin{split}
        \Phi_{\text{u}} & =
        \frac{e^{- i \omega t} \, Y_{\ell m_\ell}}
        {\sqrt{4 \pi |\omega \! - \! \omega_\text{c}| }} \,
        \begin{cases}
            \frac{1}{r_+} \left(
            e^{+ i (\omega-\omega_\text{c}) r_*} +
            \text{r}_{\text{u}} \,
            e^{- i (\omega-\omega_\text{c}) r_*}
            \right) \, ,
            &
            r_* \rightarrow -\infty \, ,
            \\
            \frac{1}{r_* \,} \,
            \text{t}_{\text{u}} \,
            e^{+ i \text{sgn}(\omega) k r_*} \, ,
            &
            r_* \rightarrow  +\infty \, ,
        \end{cases}
        \\[+6pt]
        \Phi_{\text{i}} &\hspace{-2pt} =
        \frac{e^{- i \omega t} \, Y_{\ell m_\ell}}
        {\ \ \ \ \, \sqrt{4 \pi k} \ \ \ \ } \,
        \begin{cases}
            \frac{1}{r_+} \,
            \text{t}_{\text{i}} \,
            e^{- i (\omega-\omega_\text{c}) r_*} \, ,
            &
            \, r_* \rightarrow -\infty \, ,
            \\
            \frac{1}{r_* \,} \left(
            e^{- i \text{sgn}(\omega) k r_*} +
            \text{r}_{\text{i}} \,
            e^{+ i \text{sgn}(\omega) k r_*}
            \right) \, ,
            &
            \, r_* \rightarrow  +\infty \, .
        \end{cases}
    \end{split}
\end{equation}
The normalization of the up and in solutions is determined with respect to the standard Klein--Gordon inner product.
Finally, $\text{r}_\text{u}, \text{r}_\text{i}$ are the wave amplitudes of the reflected wave relative to the incident wave, and similarly $\text{t}_\text{u}, \text{t}_\text{i}$ are the transmission amplitudes.

The up and in solutions define the reflection and transmission coefficients in terms of the amplitudes as follows
\begin{equation}\label{eq:2.15}
    \mathcal{R} =
    |r_\text{i}|^2 =
    |r_\text{u}|^2 \, ,
    \qquad
    \mathcal{T} =
    \frac{\omega - \omega_\text{c}}{k} \, |t_\text{i}|^2 =
    \frac{k}{\omega - \omega_\text{c}} \, |t_\text{u}|^2 \, .
\end{equation}
These equations follow from relationships between the amplitudes that are obtained from the conservation of the inner product (also known as Wronskian equations).
As a result, the $\mathcal{R}$ and $\mathcal{T}$ coefficients can be found from the $\text{r}$ and $\text{t}$ amplitudes obtained from either the up or the in solution.

In Appendix \ref{appss:sol}, we solve the radial equation and find the in solution \eqref{eq:A.19}, which happens to be more convenient than the up solution. From it we find the transmission coefficient \eqref{eq:A.30}, which is then used as the greybody factor in Hawking's formula.

\subsection{Spectrum above the BF bound}\label{ss:spa}

%
The wave equation is solved by splitting spacetime into a near-horizon region and a far region.
The near region of Reissner--Nordstr\"om reduces to the Bertotti--Robinson solution, which takes the form of AdS$_2 \times \mathcal{S}^2$.
As a result, the radial equation in the near region takes the form of an AdS$_2$ radial equation.
In solving this equation, the Breitenlohner--Freedman bound 
\begin{equation}\label{eq:2.16}
    \tfrac{1}{4} + \ell (\ell + 1) +
    m^2 r_+^2 -
    e^2 Q^2 > 0 \, ,
\end{equation}
shows up.
It determines the behavior of the solutions to the wave equation and as a result the emission spectrum.
In this subsection, we will take the BF bound to be satisfied.
As a result, the following parameter will show up in the spectrum
\begin{equation}\label{eq:2.17}
    \nu =
    \sqrt{\tfrac{1}{4} + \ell (\ell + 1) +
    m^2 r_+^2 -
    e^2 Q^2 } \, .
\end{equation}
In AdS$_2$/CFT$_1$, this parameter determines the conformal dimension of the dual operator as follows
\begin{equation}
    \Delta =
    \tfrac{1}{2} + \nu \, ,
\end{equation}
as we shall see in the next section.
In this section, we will proceed to use $\nu$ instead of $\Delta$, for cleaner comparison with the spectrum below the BF bound.

The BF bound is satisfied for all $\ell$ when
\begin{equation}
    e Q <
    \sqrt{ \tfrac{1}{4} + m^2 r_+^2} \, .
\end{equation}
%
When this is not the case, there will be a finite number of low $\ell$-modes that are below the BF bound, and the remaining modes will be above.
When $Q$ is larger than the following scale
\begin{equation}
    e Q \gg
    \frac{1}{1 - \sqrt{1 - \frac{m^2}{e^2}}}
    \, ,
\end{equation}
all modes up to a maximal $\ell$ are below the BF bound and give finite contribution to the total emission rate, while the modes beyond can be neglected \cite{Rakic:2026bev}.
Therefore, the case of real $\Delta$ can also be referred to as the case of small black hole and the case of complex $\Delta$ as large black holes. We will not do so, as the entire analysis can be translated to the case of the Kerr black hole, where size does not determine $\Delta$.

After the wave equation has been solved and the transmission coefficient has been obtained, the emission spectrum is found using Hawking's formula
\begin{equation}\label{eq:2.21}
    \frac{d^2 \langle N \rangle}{d\omega \, dt} =
    \frac{1}{2 \pi} \,
    \frac{\mathcal{T}}
    {e^{(\omega-\omega_\text{c})/T}-1} \, ,
\end{equation}
where $\mathcal{T}$ is the greybody factor, which is determined by the transmission coefficient \eqref{eq:2.15}, and $\omega_\text{c}$ is the critical frequency \eqref{eq:2.8}.
We will use the following notation to denote the ratio of the frequency to the temperature
\begin{equation}\label{eq:2.22}
    F =
    \frac{\omega - \omega_\text{c}}{4 \pi T} \, .
\end{equation}
We will also only consider frequencies that satisfy $|\omega-\omega_\text{c}| \lesssim T $ and therefore $F \lesssim 1$.
This causes the near equation to take the form of an AdS$_2$ wave equation, which can be solved.

From the transmission coefficient found in the appendix \eqref{eq:A.30}, the following charged scalar emission spectrum is obtained for modes above the BF bound
\begin{equation}\label{eq:2.23}
    \frac{d^2 \langle N \rangle}{d\omega \, dt} =
    \mathcal{N} \,
    (r_+ k)^{2 \nu} \,
    (r_+ T)^{2 \nu} \,
    \frac{\left| \Gamma( \frac{1}{2} +
    \nu - 2iF + i eQ) \right|^2 }
    { \ \left| 1 +
    e^{i \psi} \,
    (r_+ k)^{2 \nu} \,
    \left ( \frac{T}{\omega_*} \right)^{2 \nu}
    \frac{\Gamma(\frac{1}{2}+ \nu - 2iF + i eQ)}
    {\Gamma(\frac{1}{2}- \nu - 2iF + i eQ)} \right|^2 } \,
    e^{- 2 \pi F} \, .
\end{equation}
The overall normalization consists of the following two factors
\begin{equation}\label{eq:2.24}
    \begin{split}
        \mathcal{N}_1 & =
        \frac{(4 \pi )^{2 \nu}}{2 \pi} \,
        \left|
        \frac
        {\Gamma(\frac{1}{2} + \nu-ieQ)}
        {\Gamma(2\nu)}
        \right|^2 \, .
        \\
        \mathcal{N}_2 & =
        \frac{2^{2 \nu-1}}{\pi} \,
        \left|
        \frac
        {\Gamma(\tfrac{1}{2} \!+\! \nu \!-\! ir_+ k)}
        {\Gamma(1 \!+\! 2\nu)}
        \right|^2
        e^{\pi r_+ k} \, .
    \end{split}
\end{equation}
The denominator phase constant consists of the following two terms
\begin{equation}\label{eq:2.25}
    \begin{split}
        \tan \psi_1 & =
        - \tan \pi \nu \,
        \tanh \pi eQ \, .
        \\
        \tan \psi_2 & =
        \frac{\tan \pi \nu +
        \cot \pi (\tfrac{1}{2} + \nu) \,
        \tanh \pi k r_+}
        {1 -
        \tan \pi \nu \,
        \cot \pi (\tfrac{1}{2} + \nu) \,
        \tanh \pi k r_+} \, .
    \end{split}
\end{equation}
Finally, the following scale shows up
\begin{equation}
    \omega_* =
    \frac{1}{8 \pi}
    \left[
    \frac
    {\Gamma(+2\nu)}
    {\left|\Gamma(-2\nu)\right|}\,
    \frac
    {\Gamma(1 \!+\! 2\nu)}
    {\left|\Gamma(1 \!-\! 2\nu)\right|} \,
    \frac
    {|\Gamma(\frac{1}{2} \!-\! \nu \!-\! i eQ)|}
    {|\Gamma(\frac{1}{2} \!+\! \nu \!-\! i eQ)|} \,
    \frac
    {|\Gamma(\tfrac{1}{2} \!-\! \nu \!-\! i k r_+)|}
    {|\Gamma(\tfrac{1}{2} \!+\! \nu \!-\! i k r_+)|}
    \right]^{\frac{1}{2 \nu}}
    \frac{1}{r_+} \, .
\end{equation}

Note that the scale $\omega_*$ is proportional to $\frac{1}{r_+}$. As a result, $\frac{T}{\omega_*}$ is proportional to $r_+ T$ which is a small parameter for a near-extremal black hole. Therefore, the $\frac{T}{\omega_*}$ term can be safely ignored as it only gives next-to-leading order corrections to the spectrum.
We have included this correction to the spectrum here to show the parallels between its structure and that of the spectrum below the BF bound \eqref{eq:2.29}.
This parallel will become particularly interesting when we derive these spectra from the boundary theory in the remaining sections.

For comparison with the literature, we also write the leading-order part of the spectrum obtained by ignoring the $\frac{T}{\omega_*}$ denominator correction \eqref{eq:2.23}
\begin{equation}\label{eq:2.27}
    \frac{d^2 \langle N \rangle}{d\omega \, dt} =
    \mathcal{N} \,
    (r_+ k)^{2 \nu} \,
    (r_+ T)^{2 \nu} \,
    \left| \Gamma( \tfrac{1}{2} +
    \nu-2iF+ieQ) \right|^2 \,
    e^{- 2 \pi F} \, .
\end{equation}
%

\subsection{Spectrum below the BF bound}\label{ss:spb}

%
Let us now turn to the spectrum when the BF bound \eqref{eq:2.16} is violated. In this case, the parameter $\nu$ \eqref{eq:2.17} becomes imaginary and can be replaced by $\nu \to i \lambda$, where $\lambda$ is given by
\begin{equation}\label{eq:2.28}
    \lambda =
    \sqrt{e^2 Q^2 -
    m^2 r_+^2 -
    \tfrac{1}{4} - \ell (\ell + 1)} \, .
\end{equation}
As a result, the conformal dimension parameter $\Delta = \frac{1}{2} + i \lambda$ would be complex. We will sometimes refer to the spectrum below the BF bound as the case of complex conformal dimension, although we will never use a CFT that has a complex conformal dimension, as shall be shown in the following sections.

Using Hawking's formula \eqref{eq:2.21} and the transmission coefficient found in appendix \ref{app:weq} \eqref{eq:A.30}, the following charged scalar emission spectrum is obtained for modes below the BF bound
\begin{equation}\label{eq:2.29}
    \frac{d^2 \langle N \rangle}{d\omega \, dt} =
    \mathcal{N} \,
    \frac{\left| \Gamma( \frac{1}{2} +
    i\lambda-2iF+ieQ) \right|^2}
    { \ \left|  
    1 +
    |\zeta| \,
    (r_+ k)^{2 i \lambda} \,
    \left( \frac{T}{\omega_*} \right)^{2 i \lambda} \,
    \frac{\Gamma(\frac{1}{2}+ i\lambda - 2iF + ieQ)}
    {\Gamma(\frac{1}{2} - i\lambda - 2iF + ieQ)}
    \right|^2} \,
    e^{- 2 \pi F} \, .
\end{equation}
The overall normalization consists of the following two factors
\begin{equation}\label{eq:2.30}
    \begin{split}
        \mathcal{N}_1 & =
        \frac{\lambda}{\pi} \,
        \frac{\sinh{2 \pi \lambda}}
        {\cosh \pi (eQ - \lambda)} \, .
        \\
        \mathcal{N}_2 & =
        \frac{1}{4 \pi \lambda} \,
        \frac
        {\sinh 2 \pi \lambda}
        {\cosh \pi (r_+ k - \lambda)}
        e^{\pi (r_+ k + \lambda)} \, .
    \end{split}
\end{equation}
The modulus of the frequency-independent part of the denominator consists of the following two factors
\begin{equation}\label{eq:2.31}
    \begin{split}
        |\zeta_1| & =
        \sqrt{
        \frac{\cosh \pi (eQ + \lambda)}
        {\cosh \pi (eQ - \lambda)}
        } \, .
        \\
        |\zeta_2| & =
        \sqrt{
        \frac{\cosh \pi (k r_+ + \lambda)}
        {\cosh \pi (k r_+ - \lambda)}
        } \,
        e^{+ \pi \lambda} \, .
    \end{split}
\end{equation}
Finally, the following scale
\begin{equation}
    \omega_* =
    \frac{e^{-\frac{\kappa}{2 \lambda}}}
    {8 \pi} \,
    \frac{1}{r_+} \, .
\end{equation}
with
\begin{equation}
    \kappa =
    \text{arg} \left[
    \frac{\Gamma(-2i\lambda) \,
    \Gamma(1 \!-\! 2i\lambda) \,
    \Gamma(\frac{1}{2}+ i\lambda-ieQ) \,
    \Gamma(\tfrac{1}{2} \!+\! i\lambda \!-\! i k r_+)}
    {\Gamma(+2i\lambda) \,
    \Gamma(1 \!+\! 2i\lambda) \,
    \Gamma(\frac{1}{2}- i\lambda-ieQ) \,
    \Gamma(\tfrac{1}{2} \!-\! i\lambda \!-\! i k r_+)}
    \right] \, .
\end{equation}

Unlike in the spectrum from the previous subsection, we cannot ignore the $\frac{T}{\omega_*}$ term even though it is order of $r_+ T \ll 1$.
This is because it is raised to an imaginary power and is therefore a phase.
As a result, the modulus of the second term in the denominator is not necessarily smaller than the first.

The denominator does simplify in a special case, which we mention for comparison with the literature.
The second term in the denominator can be ignored when the charge $eQ$ is large enough.
To see this, note that the denominator depends on the following three parameters
\begin{equation}
    e Q \, ,
    \qquad
    k r_+ = r_+ \sqrt{\omega_\text{c}^2 - m^2} \, ,
    \qquad
    \lambda =
    \sqrt{e^2 Q^2 -
    \tfrac{1}{4} - \ell (\ell + 1) -
    m^2 r_+^2} \, ,
\end{equation}
each of which scale as $eQ$ when $eQ$ is large.
Furthermore, these parameters are ordered as follows
\begin{equation}
    eQ > k r_+ > \lambda \, ,
\end{equation}
with their differences at large $eQ$ given by
\begin{equation}
    \begin{split}
        eQ - k r_+ & =
        Q \, \frac{m^2}{2e } \, ,
        \\
        k r_+ - \lambda & =
        \frac{(\ell + \frac{1}{2})^2}
        {2 Q \sqrt{e^2 - m^2}} \, .
    \end{split}
\end{equation}
We find that at large charge equations \eqref{eq:2.30} and \eqref{eq:2.31} simplify as follows
\begin{equation}
    \mathcal{N} =
    \frac{1}{4 \pi^2} \,
    e^{+\pi(\lambda-eQ)} \, ,
    \qquad
    |\zeta| \sim
    e^{+ 3 \pi \lambda} \, .
\end{equation}
Furthermore, using Stirling's formula, we find that
\begin{equation}
    \left| \frac{\Gamma(\frac{1}{2}+ i\lambda-2iF+ieQ)}
    {\Gamma(\frac{1}{2}- i\lambda-2iF+ieQ)} \right| \sim
    e^{- 2 \pi \lambda} \, .
\end{equation}
As a result, the second term in the denominator of the spectrum \eqref{eq:2.29} dominates, and the first term can be ignored.
Putting these together, without expanding the $F$-dependent Gamma functions, we find the following for the spectrum in the large charge limit
\begin{equation}\label{eq:2.39}
    \frac{d^2 \langle N \rangle}{d\omega \, dt} =
    \frac{1}{2 \pi} \,
    \frac
    {1}
    {e^{2 \pi (eQ - \lambda)} + e^{- 4 \pi F}} \, .
\end{equation}
This peaks near the threshold frequency, where it takes the following value
\begin{equation}
    \frac{d^2 \langle N \rangle}{d\omega \, dt} =
    e^{- 2 \pi (eQ - \lambda)} \, ,
\end{equation}
which in the small mass $\frac{m}{e} \ll 1$ limit reduces to the well-known Schwinger pair-creation rate.
For an extension of the spectrum to frequencies beyond $|\omega-\omega_\text{c}| \lesssim T $, see \cite{Rakic:2026bev}.

Returning to the full equation \eqref{eq:2.29}, let us point out a curious feature of this spectrum.
As we said, the scale $\omega_*$ is a phase and can be written as
\begin{equation}
    \omega_*^{2 i \lambda} =
    e^{ 2 i \lambda \ln \omega_* } \, .
\end{equation}
Note that when the parameters of the problem are changed such that $\omega_*$ changes as follows
\begin{equation}\label{eq:2.42}
    \omega_* \rightarrow
    e^{\frac{n \pi}{\lambda}} \, \omega_* \, ,
    \quad n \in \mathbb{Z} \, ,
\end{equation}
the spectrum does not change.
Therefore, the spectrum exhibits discrete scale invariance\footnote{
The entire spectrum consists of a sum over the angular momentum modes. The discrete scale invariance applies mode by mode, with each mode having a different $\lambda_\ell$ which results in a different "period" in equation \eqref{eq:2.42}. Therefore, the entire spectrum does not have discrete scale invariance, instead this is a statement about the spectrum of the individual modes.
}.
This effect is most notable when $\lambda \ll 1$, i.e., right below the BF bound.
In the opposite extreme, the $\omega_*$ scale disappears from the spectrum as we just saw in the large charge limit.

Let us point out one more feature of the spectrum that results from keeping the second term in the denominator.
This spectrum does not have a well-defined $r_+ T \to 0$ limit.
This is easiest to see if we evaluate the spectrum at the critical frequencies $\omega = \omega_\text{c}$, which results in the following
\begin{equation}
    \frac{d^2 \langle N \rangle}{d\omega \, dt}
    \Bigg|_{\omega = \omega_\text{c}} =
    |\mathcal{N}|^{2} \,
    \frac{\left| \Gamma( \frac{1}{2} +
    i \lambda + i eQ) \right|^2}
    { \ \left|  
    1 +
    \left( \frac{T}{\omega_*} \right)^{2 i \lambda} \,
    |\zeta_2| \,
    e^{i \psi'} \,
    (r_+ k)^{2 i \lambda}
    \right|^2} \, .
\end{equation}
Note that the $F$-dependent Gamma functions cancel a part of $|\zeta|$ leaving $|\zeta_2|$, and they contribute an extra piece to the phase, giving a new phase $\psi'$.
The denominator is this equation can further be simplified as follows
\begin{equation}\label{eq:2.44}
    \frac{d^2 \langle N \rangle}{d\omega \, dt}
    \Bigg|_{\omega = \omega_\text{c}} =
    |\mathcal{N}|^{2} \,
    \frac{\left| \Gamma( \frac{1}{2} +
    i \lambda + i eQ) \right|^2}
    { 1 +
    2 \, |\zeta_2| \, \cos (
    2 \lambda \ln \frac{T}{\omega_*} \, r_+ k + \psi'
    )
    + |\zeta_2|^2 } \, .
\end{equation}
Remembering that $\omega_* \sim \frac{1}{r_+}$, this shows that an $r_+ T \to 0$ limit does not exist.
This was first pointed out by \cite{Starobinskii:1973a}.
We leave further discussion for Section \ref{sec:disc} of how this result can be interpreted.
%

\section{Boundary theory above the BF bound}\label{sec:bndtha}

In this section, we will discuss the conditions needed to define a theory in the near-horizon AdS$_2$ bulk and its dual boundary theory.
Our goal will be to compute the retarded two-point correlator and the spectral density in this boundary theory, which we will do using the holographic dictionary.
The general procedure will be illustrated above the BF bound, where the theories and their correlators are well-known.
We will then extend this below the BF bound in the next section.

\subsection{Boundary theory from \texorpdfstring{AdS\textsubscript{2}}{AdS2} bulk}\label{ss:thAdS2}

The near-horizon region of Reissner--Nordstr\"om consists of the AdS$_2 \times \mathcal{S}^2$ spacetime.
To see this, we introduce the following radial coordinate
\begin{equation}\label{eq:3.1}
    r =
    r_+ +
    \frac{r_+^2}{z} -
    \frac{\delta r}{2} \, .
\end{equation}
Then, we ignore terms of order $\frac{\delta r \, z}{r_+^2}$ and higher in the metric and vector potential.
In this limit, the metric reduces to
\begin{equation}
    ds^2 =
    \frac{r_+^2}{z^2}
    \left[
    - h(z) \, dt^2 + \frac{dz^2}{h(z)}
    \right] +
    r_+^2 \, d\Omega^2_2 \, ,
    \qquad
    h(z) =
    1 - \frac{z^2}{z_+^2} \, ,
\end{equation}
The first term is an AdS$_2$ spacetime with $ L_{2} = r_+ $ and the second is a sphere with radius $r_+$.
The $z$ coordinate goes from the horizon at $z_+ = \frac{2 r_+^2}{\delta r} = \frac{1}{2 \pi T}$ the AdS$_2$ at $z \to 0$.
Furthermore, the vector potential reduces to the following
\begin{equation}
    A =
    Q \left( \frac{1}{z} -
    \frac{1}{z_\text{h}} \right) dt \, .
\end{equation}
When we take $T \to 0$, these coordinates reduce to the standard AdS$_2$ Poincare coordinates.

We can dimensionally reduce the 4D scalar field action on the $\mathcal{S}^2$, which results in a 2D action where each mode become an AdS$_2$ scalar with an effective mass given by
\begin{equation}
    m_\text{e}^2 =
    m^2 + \frac{\ell (\ell + 1)}{r_+^2} \, .
\end{equation}
As a result, each mode satisfies the AdS$_2$ charged scalar wave equation
\begin{equation}\label{eq:3.5}
    \left( D_a \, D^a -
    m_\text{e}^2 \, \right) \Phi =
    0 \, ,
    \qquad
    D_a =
    \nabla_a - i e A_a \, .
\end{equation}
We will use Latin indices for the AdS$_2$ tensors and Greek indices for the higher-dimensional tensors.
We will consider solutions to this equation that take the following form
\begin{equation}
    \Phi(t,z) =
    e^{- i (\omega - \omega_\text{c} ) t} \,
    \phi_\omega(z) \,
    \qquad
    \omega_\text{c} =
    \frac{eQ}{r_+} \, .
\end{equation}
This equation takes the same form as the 4D equation in the near-horizon region.
For its solutions, see appendix \ref{appss:AdS2}.
The asymptotics of these solutions at the boundary of AdS$_2$ plays an important role in defining the quantum theory in the bulk.
At $z \to 0$, these solutions behave as
\begin{equation}\label{eq:3.7}
    \phi(t,z) \sim
    \alpha(t) \, z^{\frac{1}{2} - \nu} +
    \beta(t) \, z^{\frac{1}{2} + \nu} \, ,
    \qquad
    z \ll 1 \, .
\end{equation}
In this section we work above the BF bound, thus $\nu \in \mathbb{R}$.
The main difference between the theories above and below the BF bound can be traced back to this boundary behavior of the bulk solutions.

To build a Hilbert space in AdS$_2$, we use the following standard Klein--Gordon inner product
\begin{equation}
    \langle \phi_1 , \phi_2 \rangle =
    i \int_{\Sigma} dz \,
    \sqrt{h} \, n^a
    \left[ \phi_1^* D_a \phi_2 -
    (D_a \phi_1)^* \phi_2 \right] \, .
\end{equation}
We evaluate it on constant $t$ slices, which gives
\begin{equation}\label{eq:3.9}
    \langle \phi_1 , \phi_2 \rangle =
    i \int_{0}^{z_+} \frac{dz}{h} \,
    \left[ \phi_1^* D_t \phi_2 -
    (D_t \phi_1)^* \phi_2 \right] \, .
\end{equation}
It defines the following current density
\begin{equation}
    j^a =
    - i g^{ab} \left[
    \phi_1^* D_b \phi_2 -
    (D_b \phi_1)^* \phi_2
    \right] \, .
\end{equation}

Unlike flat space, the boundary of AdS$_2$ at $z=0$ is a timelike boundary.
Thus, appropriate boundary conditions have to be imposed for the resulting quantum theory to be well-defined.
First, the solutions to \eqref{eq:3.5} that will become the one-particle wavefunctions must have a finite norm with respect to the KG inner product.
For this, we need to check whether \eqref{eq:3.9} is finite at the $z \to 0$ edge of $\Sigma$.
Plugging in the asymptotics of the solution \eqref{eq:3.7} into \eqref{eq:3.9} we find the following integral
\begin{equation}
    \int_{0} dz \, z^{-(2 \nu + 1)} < \infty
    \quad
    \text{if}
    \quad
    \nu < \tfrac{1}{2} \, .
\end{equation}
Note that the $\beta(t)$ solution always has finite norm.
Therefore, when $\nu < \tfrac{1}{2}$\footnote{
In the neutral case, this condition is $\nu < 1$. The difference comes from the fact that the vector potential term dominates the KG integral in the charged case.
}, any solution satisfies this condition.
Otherwise we have to set $\alpha(t) = 0$.

A second condition required for unitarity is that the KG inner product must be conserved in time.
This reduces to the requirement that there be no inner product current flux through the $z=0$ timelike boundary 
\begin{equation}\label{eq:3.12}
    \frac{d}{dt}
    \langle \phi_1 , \phi_2  \rangle =
    - i h (\phi^*_1 \partial_z \phi_2 -
    \partial_z \phi^*_1 \phi_2) \Big|_{z \to 0} \, ,
\end{equation}
which implies another boundary condition at $z=0$.
If we plug in the wavefunction asymptotics \eqref{eq:3.7} into this equation, we find
\begin{equation}
    \frac{d}{dt}
    \langle \phi_1 , \phi_2 \rangle =
    - 2 i \nu \,
    (\alpha_1^* \beta_2 - \beta_1^* \alpha_2) \, .
\end{equation}
Therefore, we must have the coefficient functions $\alpha(t)$ and $\beta(t)$ satisfy
\begin{equation}\label{eq:3.14}
    \alpha = 2 \nu \, g \, \beta \, ,
    \qquad g \in \mathbb{R} \, .
\end{equation}
We will refer to this as the vanishing flux condition.
When $\nu > \frac{1}{2}$, we said that the finite norm condition requires $\alpha(t) = 0$ and thus the flux condition is automatically satisfied.
Otherwise, \eqref{eq:3.14} must be imposed and a $g$ must be chosen for a theory to be defined.

Once solutions have been found that satisfy these conditions, the standard procedure of canonical quantization can be performed.
The field is promoted to an operator.
The coefficients in its expansion are promoted to creation and annihilation operators, and the canonical commutation relations are imposed.
These can then be used to define a vacuum state (the Boulware vacuum) and to build the rest of the Fock space on top of it.
We will use the standard AdS$_2$ Hartle-Hawking state, which has the structure of a thermal density matrix built on top of this Fock space and results in correlation functions that are smooth at the horizon (see \cite{Spradlin:1999bn} for a discussion of AdS$_2$ vacua).

Once a well-defined theory is defined in the bulk, we can define a theory on the boundary as follows.
We first define the boundary operator $\mathcal{O}$ that is dual to the bulk field operator $\Phi$ by taking the limit of the latter and stripping off its radial dependence.
The boundary operator can then be used to define the boundary creation and annihilation operator, which can be used to build the boundary Fock space.
This construction gives a bulk and boundary Hilbert space that agree mode by mode.

The resulting boundary theory is a generalized free field theory, meaning all correlators that we calculate are fixed by the two-point correlation function and determined using Wick's theorem.
Not every boundary theory obtained in this way will be a CFT, but we leave this discussion to the specific theories that will be defined in \ref{ss:stq}, \ref{ss:deform} and \ref{sec:bndthb}.

\subsection{Correlators from the holographic dictionary}\label{ss:holdic}

%
Observables such as correlation functions in the boundary theory can be computed by working in the bulk and then taking the limit towards the boundary.
We will instead take an alternative route, which is through the holographic dictionary.

Let us first discuss the variational problem in AdS$_2$.
The bulk action that results in the scalar field equation of motion \eqref{eq:3.5} is given by
\begin{equation}
    S =
    - \int_{\mathcal{M}} d^2x \,
    \sqrt{- g} \left[
    g^{ab} \, (D_a \phi)^* \,
    D_b \phi +
    m_\text{e}^2 \, \phi^* \, \phi\right] \, .
\end{equation}
The manifold $\mathcal{M}$ is taken to be AdS$_2$ with $z \in [z_+, \epsilon]$ and $t \in [t_1, t_2]$, where $\epsilon$ is a small cut-off placed near the asymptotic boundary.
The first variation of this action after partial integration results in a bulk term that goes to zero on-shell and a boundary term that takes the following form
\begin{equation}
    \delta S =
    - \oint_{\partial \mathcal{M}}
    d \Sigma_a 
    \left(
    \delta \phi \, D^a \phi^* +
    \delta \phi^* \, D^a \phi
    \right) \, .
\end{equation}
By imposing standard boundary conditions at the horizon and the time slices, these terms vanish\footnote{For a Lorentzian manifold, there are different choices that can be made here. We will follow the standard Son--Starinets \cite{Son:2002sd} prescription for retarded correlators, which we introduce at the end of this subsection.}. As a result, only the following boundary term at the $z = \epsilon$ cut-off surface is left
\begin{equation}\label{eq:3.17}
    \delta S =
    \int_{z = \epsilon} dt \,
    \left(
    \delta \phi \, \partial_z \phi^* +
    \delta \phi^* \, \partial_z \phi
    \right) \, .
\end{equation}
As we shall see, this term can have divergences, which can be written as total variations and removed with appropriate boundary counter-terms.
The following counter-terms will be used in the coming sections
\begin{equation}\label{eq:3.18}
    \int_{z = \epsilon} dt \sqrt{- \gamma} \,
    |\phi|^2 \, ,
    \quad
    \int_{z = \epsilon} dt \sqrt{- \gamma} \left(
    \phi^* n^a D_a \phi +
    \text{c.c.} \right) \, ,
    \quad
    \int_{z = \epsilon} dt \sqrt{- \gamma} \,
    |n^a D_a \phi|^2 \, .
\end{equation}
After the divergent piece is removed, we are left with a piece that cannot be written as a total variation.
We will write this term as follows
\begin{equation}\label{eq:3.19}
    \delta S_\text{ren} =
    \int_{z = \epsilon} dt \left(
    R^* \, \delta J +
    R \, \delta J^* \right) \, .
\end{equation}
This term vanishes only once the boundary condition $\delta J = 0$ is imposed.
It turns out that for any available boundary condition obtained from the vanishing flux condition \eqref{eq:3.14} from the previous subsection, a counterterm can be found that results in a variational problem \eqref{eq:3.19} that has $\delta J =0$ on that boundary condition.

Once the boundary conditions have been chosen, defining the bulk and boundary theory, and the corresponding boundary action counter-term has been found, the holographic (GKPW) dictionary can be used.
The dictionary is used to relate observable in the bulk theory to those of the boundary theory.
It consists of the following statement
\begin{equation}
    Z_\text{bulk}[\Phi \to J] =
    \langle e^{i \int dt \left(
    \mathcal{O} J^* +
    \mathcal{O}^\dagger J \right)} \rangle \, .
\end{equation}
The left-hand side is a path integral over the bulk fields with boundary conditions prescribed by $J$.
The right-hand side has the structure of a generating functional for the boundary theory with $J$ being the boundary source.
The dictionary can be used in both directions.
We will use it to compute boundary correlation functions from the bulk.

In general, the bulk path integral is taken over all allowed field configurations.
We will use the common technique of evaluating it in the semi-classical limit where it can be approximated by 
\begin{equation}\label{eq:3.21}
    Z_\text{bulk}[\phi \to J] =
    e^{i \, S_\text{on-shell}} \, .
\end{equation}

The boundary observables are generated by taking functional-derivatives with respect to $J$ of both sides of the dictionary.
To calculate the bulk side, we use the semi-classical approximation \eqref{eq:3.21} and the variation of the one-shell action \eqref{eq:3.19}.
Taking the first derivative gives the standard
\begin{equation}
    \langle \mathcal{O} \rangle =
    \frac{\delta S_\text{on-shell}}{\delta J^*} = R \, ,
\end{equation}
which shows that the $R$ in equation \eqref{eq:3.19} is the boundary theory response to a source.

We will mostly be interested in the retarded two-point correlation function or Green's function.
In the context of linear response theory, when a system is perturbed by an external time-dependent source of the form of
\begin{equation}
    H_\text{int} =
    - \left( J^*(t) \, \mathcal{O} +
    J(t) \, \mathcal{O}^\dagger \right) \, ,
\end{equation}
the response of the system can be found using perturbation theory.
The following is found
\begin{equation}
    \langle \mathcal{O}(t) \rangle =
    \int_{-\infty}^{+\infty} dt' \,
    G(t-t') \, J(t') \, ,
\end{equation}
which defines the time-domain retarded Green's function of the operator $\mathcal{O}$
\begin{equation}\label{eq:3.24}
    G(t-t') =
    + i \, \theta(t-t') \, \langle [ \mathcal{O}(t-t') ,
    \mathcal{O}^\dagger (0) ] \rangle \, .
\end{equation}
Using the holographic dictionary, this can be written in terms of the bulk on-shell action as follows
\begin{equation}
    G(t - t') =
    \frac{\delta \langle \mathcal{O}(t) \rangle}
    {\delta J(t')} =
    \frac{\delta^2 S_\text{on-shell}}
    {\delta J^*(t) \, \delta J(t')} \, .
\end{equation}

We will be interested specifically in the frequency-domain retarded Green's function, which can be determined using a shortcut, due to \cite{Son:2002sd}, which side-steps the bulk on-shell action and calculates it directly from the bulk wave equation.
First, note that equation \eqref{eq:3.24} yields the following formula for the frequency domain Green's function
\begin{equation}\label{eq:3.27}
    G_\omega =
    \frac{R_\omega}{J_\omega} \, ,
\end{equation}
where $R_\omega$, $J_\omega$ and $G_\omega$ are all Fourier transform.
The Son--Starinets prescription amounts to the following statement.
Among the bulk solutions that satisfy the boundary conditions $\delta J = 0$, the one that satisfies an in-going boundary condition at the horizon $z = z_+$ gives the response $R_\omega$ needed to calculate the retarded Green's function through equation \eqref{eq:3.27}.
Thus, to find this Green's function, the AdS$_2$ wave equation needs to be solved with the correct boundary conditions.
This can be found in Appendix \ref{app:corr}.

Finally, let us define the spectral density (or spectral function), which can be obtained from the frequency-domain retarded Green's function as follows
\begin{equation}\label{eq:3.28}
    \rho =
    2 \, \text{Im} \, G_\omega \, .
\end{equation}
For a more detailed overview of Green's functions, the spectral density and their properties, see appendix \ref{app:corr}.
Let us point out one important property that any physical spectral density must satisfy
\begin{equation}\label{eq:3.29}
    \text{sgn}(\omega - \omega_\text{c}) \,
    \rho(\omega) \geq
    0 \, .
\end{equation}
In particular, we must have
\begin{equation}
    \rho(\omega_\text{c}) =
    0 \, .
\end{equation}
We use the $\omega - \omega_\text{c}$ frequency here as the Hartle-Hawking state is a thermal state with respect to it.
For the remainder of this section and the next, our goal will be to calculate the spectral density in each theory that we define, as it is the boundary observable that appears in the golden rule for the transition rate.

Before moving on, let us summarize the procedure for defining the boundary theory and calculating its Green's function that we will use in the coming sections.
To define a bulk theory, we must choose a boundary condition at the timelike AdS$_2$ boundary.
The available boundary conditions are determined by the vanishing inner product flux condition \eqref{eq:3.14}.
This defines both the bulk and boundary quantum theories.
Furthermore, this boundary condition determines the boundary source function $J$, which then determines the response function $R$ through the variation of the on-shell action.
Then, equation \eqref{eq:3.27} is used to calculate the frequency domain boundary retarded Green's function in that theory with $J_\omega$ and $R_\omega$ determined by solving the bulk wave equation with ingoing boundary conditions at the horizon.
Most of this procedure should be known to experts.
Our goal will be to show that it can cleanly be extended below the BF bound.

\subsection{Standard quantization}\label{ss:stq}

%
Let us start with the theory defined by the boundary condition that has $g=0$.
This is the standard holographic prescription which requires fixing the non-normalizable mode when $\nu > \frac{1}{2}$, but as we saw it is one in a continuum of options when $\nu < \frac{1}{2}$.
In the bulk, this gives a wavefunction at each $\omega \in \mathbb{R}$, which can be found in \ref{appss:AdS2}.

The boundary operator can be defined from the bulk operator as follows
\begin{equation}\label{eq:3.31}
    \mathcal{O}(t) =
    2 \nu \,
    \lim_{z \to 0} \, z^{- \Delta} \, \Phi(t, z) \, ,
\end{equation}
where the proportionality constant will be determined later through the action.
This defines a CFT$_1$, i.e., a conformal quantum mechanics, on the boundary, which consists of a charged operator $\mathcal{O}$ and its adjoint $\mathcal{O}^\dagger$ with charge $e$ and scaling dimension
\begin{equation}
    \Delta =
    \tfrac{1}{2} + \nu \, ,
    \qquad
    \nu =
    \sqrt{\tfrac{1}{4} + \ell (\ell + 1) +
    r_+^2 m^2 - e^2 Q^2 } \, ,
\end{equation}
determined by the scaling of $\beta(t)$ in \eqref{eq:3.7}.
From this we can build composite operators, which through the state-operator correspondence can be mapped onto the Fock space states that can be obtained by direct construction as described in subsection \ref{ss:thAdS2}.

This procedure is referred to as standard quantization.
For completeness, let us only mention the opposite extreme, where $\delta \beta = 0$ is imposed, which as we said is only possible when $\nu < \frac{1}{2}$.
This results in a theory of an operator with scaling dimension $1- \Delta$. This is referred to as alternative quantization \cite{Klebanov:1999tb}.

In standard quantization, the on-shell variation of the action \eqref{eq:3.17} in terms of $\alpha(t)$ and $\beta(t)$ after substituting equation \eqref{eq:3.7} is found to be
\begin{equation}
    \delta S =
    \int_{z = \epsilon} dt \,
    \left[
    (\tfrac{1}{2} - \nu) \,
    \epsilon^{- 2 \nu} \,
    \delta |\alpha|^2 +
    (\tfrac{1}{2} + \nu) \,
    ( \beta^* \delta \alpha + \beta \delta \alpha^* ) +
    (\tfrac{1}{2} - \nu) \,
    (\alpha^* \delta \beta + \alpha \delta \beta^*)
    \right] \, .
\end{equation}
The first term is divergent, but it is written as a total variation and thus it can be eliminated with the following counter-term.
\begin{equation}
    S_\text{ct} =
    - \frac{\frac{1}{2} - \nu}{r_+} \int_{z = \epsilon} dt
    \sqrt{-\gamma} \, |\phi|^2 \, .
\end{equation}
This counter-term happens to remove both the divergence and the $\delta \beta$ terms leading to\footnote{If we had taken $\nu > \frac{1}{2}$, additional divergent terms would appear, which would require higher-derivative counter-terms.}
\begin{equation}\label{eq:3.35}
    \delta S_{\text{ren}} =
    2 \nu \int_{z = \epsilon} dt
    \left( \beta^* \delta \alpha +
    \beta \delta \alpha^* \right) \, .
\end{equation}
Therefore, equation \eqref{eq:3.35} corresponds to a theory with the boundary condition $\delta \alpha = 0 $.
Comparison with equation \eqref{eq:3.19} gives us the following source and response functions
\begin{equation}
    J =
    \alpha \, ,
    \qquad
    R =
    2 \nu \, \beta \, .
\end{equation}
This confirms the proportionality constant that we used in defining the boundary operator from the bulk \eqref{eq:3.31}.

Using equation \eqref{eq:3.27} for the frequency-space Green's function in terms of the source and response, we find
\begin{equation}\label{eq:3.37}
    G_0 =
    2 \nu \,
    \frac{\beta_\omega}{\alpha_\omega} \, .
\end{equation}
We will use the label "$0$" for the standard quantization Green's function.
Solving the bulk wave equation with ingoing boundary conditions at the horizon gives $\alpha_\omega$ and $\beta_\omega$ (see appendix \ref{appss:AdS2}), which results in the following Green's function
\begin{equation}
    G_0 =
    2\nu \,
    (4 \pi T)^{2 \nu} \,
    \frac{\Gamma(- 2 \nu) \,
    \Gamma(\frac{1}{2} + \nu - i eQ) \,
    \Gamma(\frac{1}{2} + \nu - 2 i F + i eQ)}
    {\Gamma(+ 2 \nu) \,
    \Gamma(\frac{1}{2} - \nu - i eQ) \,
    \Gamma(\frac{1}{2} - \nu - 2 i F + i eQ)} \, .
\end{equation}
The frequency-independent part of $G$ can be written as a modulus times a phase as follows
\begin{equation}
    G_0 =
    |\mathcal{C}| \,
    e^{i \psi_1} \,
    T^{2 \nu} \,
    \frac
    {\Gamma(\frac{1}{2} + \nu - 2 i F + i eQ)}
    {\Gamma(\frac{1}{2} - \nu - 2 i F + i eQ)} \, ,
\end{equation}
where $\psi_1$ is the same as in equation \eqref{eq:2.25} and $|\mathcal{C}|$ is given by
\begin{equation}
    |\mathcal{C}| =
    (4 \pi)^{2 \nu} \,
    \frac{\left|\Gamma(1 - 2\nu)\right|}{\Gamma(2\nu)} \,
    \frac
    {\left|\Gamma(\frac{1}{2} + \nu-ieQ)\right|}
    {\left|\Gamma(\frac{1}{2} - \nu-ieQ)\right|} \, .
\end{equation}
From the Green's function, the following spectral density is found using equation \eqref{eq:3.28}
\begin{equation}\label{eq:3.41}
    \rho_0 =
    \mathcal{N}_1 \,
    T^{2 \nu} \,
    \left|
    \Gamma \left( \tfrac{1}{2} + \nu
    - 2 i F + i e Q \right)
    \right|^2 \,
    2 \sinh 2 \pi F \, ,
\end{equation}
where $\mathcal{N}_1$ is the same as in equation \eqref{eq:2.24}.
This spectral density satisfies the positivity property given in equation \eqref{eq:3.29}.

\subsection{Turning on the deformation}\label{ss:deform}

Let us now turn to the theory defined by the boundary condition that has $g \neq 0$, i.e., $\alpha = 2 \nu \, g \, \beta$.
In the bulk, this gives a wavefunction at each $\omega \in \mathbb{R}$.
If $g < 0$, solutions can also be found at complex frequencies which leads to instabilities, so we will only consider $g > 0$.

The boundary operator can be defined as before, but now the leading mode in \eqref{eq:3.7} is the one with $\alpha$, so we take
\begin{equation}\label{eq:3.42}
    \mathcal{O}_g(t) =
    \frac{1}{g} \,
    \lim_{z \to 0} \,
    z^{\Delta - 1} \, \Phi(t, z) \, .
\end{equation}
Note that the coefficients $\alpha$ and $\beta$ have different units (they multiply different powers of $z$), so $g$ must have units, and thus it defines a scale.
As a result, the boundary theory cannot be a CFT.
Instead, it should be thought of as an irrelevant deformation of the IR CFT obtained through standard quantization in the previous subsection \cite{Faulkner:2010tq,Faulkner:2010jy}.
This will become clear once we discuss the boundary action that needs to be added to define this theory.
As an irrelevant deformation, it describes the long-distance or low-energy corrections to the IR CFT, which will be visible in the observables that we calculate.
This description is natural when AdS$_2$ is embedded in a higher-dimensional spacetime \cite{Liu:2009dm,Faulkner:2009wj}, which is the case in this work.

Let us now turn to the action.
In the previous subsection, we found that after removal of the divergent term from the variation, equation \eqref{eq:3.35} was obtained.
To obtain a variation that is zero when the $\alpha = 2 \nu \, g \, \beta$ boundary condition is set, the following boundary term needs to be added
\begin{equation}
    S_{\text{ct-}g} =
    - (2 \nu)^2 \, g
    \int_{z = \epsilon} dt \, |\beta|^2 \, .
\end{equation}
This can be written in covariant form using the counter-terms in \eqref{eq:3.18}, which results in
\begin{equation}
    S_{\text{ct-}g} =
    - \frac{g \, \epsilon^{- 2 \nu}}{r_+}
    \int_{z = \epsilon} dt \,
    \sqrt{-\gamma} \,
    \left|
    (L \, n^a D_a + 1 - \Delta ) \, \phi
    \right|^2 \, .
\end{equation}
From this equation, it is clear that $g$ has engineering units equal to $[E]^{-2\nu}$.
This means that we are deforming the CFT action from the previous subsection by an irrelevant deformation.
This leads to the following renormalized action
\begin{equation}
    \delta S_{\text{ren-}g} =
    2 \nu \int_{z = \epsilon} dt \left[
    \beta^* \delta (\alpha - 2 \nu \, g \, \beta) + \text{c.c.}
    \right] \, .
\end{equation}
Comparison with equation \eqref{eq:3.19} gives us the following source and response for this theory
\begin{equation}
    J_{g} = \alpha - 2 \nu \, g \, \beta \, ,
    \qquad
    R_{g} = 2 \nu \, \beta \, .
\end{equation}

Using equation \eqref{eq:3.27} for the frequency space Green's function in terms of the source and response, we find
\begin{equation}
    G_g =
    \frac
    {2 \nu \, \beta_\omega}
    {\alpha_\omega - 2 \nu \, g \, \beta_\omega} \, .
\end{equation}
Written in terms of the standard quantization Green's function, this reads
\begin{equation}
    G_g =
    \frac{G_0}{1 - g \, G_0} \, .
\end{equation}
From the Green's function, the following spectral density is found using equation \eqref{eq:3.28}
\begin{equation}
    \rho_{g} =
    \frac{\rho_0}
    {|1 - g \, G_0|^2} \, .
\end{equation}
Since $g$ is a parameter that is yet to be specified, i.e., it has to be chosen for the theory to be defined, let us redefine it as follows
\begin{equation}
    g \to
    \frac{1}{|\mathcal{C}|} \, g \, .
\end{equation}
This way, the normalization of the standard quantization Green's function $|\mathcal{C}|$ is absorbed into $g$ giving the following simpler equation for the spectral density
\begin{equation}
    \rho_g =
    \mathcal{N}_1 \,
    T^{2 \nu} \,
    \frac{\left|
    \Gamma \left( \tfrac{1}{2} + \nu
    - 2 i F + i e Q \right)
    \right|^2}
    { \ \left| 1 +
    g \,
    e^{i \psi_1} \,
    T^{2 \nu}
    \frac{\Gamma(\frac{1}{2}+ \nu-2iF+ieQ)}
    {\Gamma(\frac{1}{2}- \nu-2iF+ieQ)} \right|^2 } \,
    2 \sinh 2 \pi F \, ,
\end{equation}
where $\mathcal{N}_1$ and $\psi_1$ can be found in equations \eqref{eq:2.24} and \eqref{eq:2.25}.
Notice that the units of $g$ match the inverse units of $T^{2 \nu}$ giving a unitless combination.
Furthermore, this function has the property that as the temperature scale $T$ is lowered relative to $g$, the IR result $\rho_0$ \eqref{eq:3.41} is approached, as should be the case for a theory corrected by an irrelevant operator.

If the source and response in equation \eqref{eq:3.7} were rescaled, the Green's function would also get rescaled and the denominator in the spectral density would so too.
Any such rescaling could then be absorbed into the definition of $g$.
Notice that a rescaling could not change the phase $\psi_1$ in the denominator, and thus it is a definite prediction of this boundary theory.
This implies that if this density were used to calculate an emission rate, it could not match the Hawking rate from the previous subsection \eqref{eq:2.23} due to the disagreement with the phase in their denominators.
%

\section{Boundary theory below the BF bound}\label{sec:bndthb}

In this section, we consider a near-horizon theory for modes below the BF bound.
We use the framework introduced in the previous section.
Our goal is to obtain a well-defined boundary theory and compute its retarded correlator and spectral density.

\subsection{Theory definition}\label{ss:thdef}

Let us start by defining a quantum theory in the AdS$_2$ bulk.
The same scalar wave equation \eqref{eq:3.5} holds, but now the solution asymptotics is given by
\begin{equation}\label{eq:4.1}
    \phi(t,z) \sim
    \alpha(t) \, z^{\frac{1}{2} - i \lambda} +
    \beta(t) \, z^{\frac{1}{2} + i \lambda} \, ,
\end{equation}
where $\lambda$ is given in \eqref{eq:2.28}.
Let us first check the norm of these solutions.
Notice that both terms are oscillatory functions.
As a result, there is no regime where one diverges and its coefficient must be set to zero.
Then, let us check the vanishing flux condition.
Plug this asymptotic behavior into equation \eqref{eq:3.12} gives the following
\begin{equation}
    \frac{d}{dt}
    \langle \phi_1 , \phi_2 \rangle =
    2 \lambda \,
    (\beta_1^* \beta_2 - \alpha_1^* \alpha_2) \, .
\end{equation}
Therefore, the boundary condition we must impose to get a unitary theory is given by
\begin{equation}\label{eq:4.3}
    \beta = e^{i \theta} \, \alpha \, ,
    \qquad
    \theta \in \mathbb{R} \, .
\end{equation}
This equation implies that we cannot have only one of $\alpha$ and $\beta$ fixed as we did in standard quantization\footnote{If we did, we would get a non-unitary CFT with a complex conformal dimension. Such theories have been studied in the literature \cite{Gorbenko:2018dtm}, but we will not use them here.}.

Imposing the boundary condition \eqref{eq:4.3} in the bulk picks out a solution to the wave equation at each $\omega \in \mathbb{R}$.
These solutions can be used to build a bulk Hilbert as before.
Then, a boundary operator can be defined from the bulk operator by taking it to the AdS$_2$ boundary and stripping off the radial dependence.
Since neither solution dominates, the following more general equation has to be used
\begin{equation}\label{eq:4.4}
    \mathcal{O}_\theta =
    - \lim_{z \to 0} \,
    z^{-\frac{1}{2}-i\lambda} \,
    (r_+ n^a D_a + \tfrac{1}{2} - i \lambda ) \,
    \Phi \, .
\end{equation}
Note that this reduces to equations \eqref{eq:3.31} and \eqref{eq:3.42} for standard quantization and the $g$-deformed theory.

The constant $e^{i \theta}$ should be thought of as a scale raised to an imaginary power, which is determined by the complex scaling dimensions of $\alpha$ and $\beta$.
Thus, a choice of $\theta$ amounts to choosing a scale that defines the theory just as $g$ defined the deformed CFT above the BF bound.
As a result, the boundary theory is again not a CFT.
It is also not a deformation of a CFT.
Furthermore, $\theta$ can be any real number, but as a phase, it is periodic $\theta \to \theta + 2 \pi$.
As a result, it will define a theory that has discrete scale invariance, which will be apparent from the Green's function and the spectral density that we will calculate.

Before moving on, we should mention that in addition to a solution at each $\omega \in \mathbb{R}$, we also find solutions at a discrete set of pairs of complex frequencies.
As we mentioned for the case of $g < 0$, these correspond to instabilities.
Here, this is the usual statement that breaking the BF bound results in an unstable theory.
We leave further discussion of this issue for subsection \ref{ss:inst}, after the Green's function and spectral density have been introduced.

Having defined the bulk and boundary theories, let us turn to the action to identify the boundary source and response through the holographic dictionary.
The on-shell variation of the action \eqref{eq:3.17} in terms of $\alpha(t)$ and $\beta(t)$ after substituting equation \eqref{eq:4.1} is found to be
\begin{equation}
    \delta S =
    \int_{z = \epsilon} dt
    \left[
    \delta F
    +
    i \lambda \left[ \left( \alpha^* \delta \alpha -
    \alpha \delta \alpha^* \right) -
    \left( \beta^* \delta \beta -
    \beta \delta \beta^* \right) \right]
    \right] \, ,
\end{equation}
where the $F$ is given by
\begin{equation}
    F =
    \tfrac{1}{2} \left( |\alpha|^2 +
    |\beta|^2 \right)
    +
    \Delta \, \epsilon^{2 i \lambda} \alpha^* \beta +
    \Delta^* \, \epsilon^{- 2 i \lambda} \alpha \beta^* \, .
\end{equation}
The latter two terms are divergent. We eliminate this whole term with the following counter-term
\begin{equation}
    S_\text{ct} =
    \tfrac{1}{2}
    \int_{z = \epsilon} dt \, \sqrt{- \gamma} \,
    n^a \nabla_a |\phi|^2 \Big|_{z = \epsilon} \, .
\end{equation}
This leads to the following
\begin{equation}\label{eq:4.8}
    \delta S_\text{ren} =
    i \lambda \int_{z = \epsilon} dt
    \left[
    \left( \alpha^* \delta \alpha -
    \alpha \delta \alpha^* \right) -
    \left( \beta^* \delta \beta -
    \beta \delta \beta^* \right)
    \right] \, .
\end{equation}
We cannot eliminate both terms by fixing only one of $\alpha$ or $\beta$, which agrees with what we found from the vanishing flux condition.
To produce a variation that goes to zero when the boundary condition \eqref{eq:4.3} is satisfied, the following boundary terms needs to be added
\begin{equation}
    S_{ \text{ct-}\theta} =
    2 \lambda \int_{z = \epsilon} dt \,
    \text{Im} \left(
    e^{i \theta} \alpha^* \beta
    \right) \, .
\end{equation}
Written in covariant form, the boundary term reads
\begin{equation}
    S_{ \text{ct-}\theta} =
    - \frac{1}{2 \lambda \, r_+} \int_{z = \epsilon} dt \,
    \text{Im} \left[
    e^{i \theta} \, \epsilon^{- 2 i \lambda} \,
    \left( r_+ n^a D_a + \Delta^* \right) \phi^* \,
    \left( r_+ n^a D_a + \Delta^* \right) \phi
    \right] \, ,
\end{equation}
which also confirms that $e^{i \theta}$ has units of a scale raised to an imaginary power.
Adding this boundary term to \eqref{eq:4.8} leads to the following renormalized action
\begin{equation}
    \delta S_{\text{ren-}\theta} =
    - i \lambda \int_{z = \epsilon} dt \left(
    \left( \alpha + e^{i \theta} \beta \right)^*
    \delta \left( \alpha - e^{i \theta} \beta \right) +
    \text{c.c.} \right) \, .
\end{equation}
Comparison with equation \eqref{eq:3.19} gives us the following source and response for this theory
\begin{equation}
    J_\theta =
    \alpha - e^{i \theta} \beta \, ,
    \qquad
    R_\theta =
    - i \lambda \left(
    \alpha + e^{i \theta} \beta
    \right) \, .
\end{equation}
One can check that the proportionality constant of this response agrees with the operator definition given in equation \eqref{eq:4.4}.

\subsection{Correlators and spectral function}\label{ss:corr}

%
Let us first compute the Green's function which would be obtained if we had fixed $\alpha$ as we did for standard quantization above the BF bound.
We will define this function as follows
\begin{equation}\label{eq:4.13}
    \mathcal{G} =
    \frac{\beta_\omega}{\alpha_\omega} \, ,
\end{equation}
where $\alpha_\omega$ and $\beta_\omega$ are obtained from the bulk wave equation solution with ingoing boundary conditions at the horizon.
Since the solutions to the wave equation \eqref{eq:3.5} are analytic in $\nu$, we can just replace $\nu \to i \lambda$ in the standard quantization Green's function (see equation \eqref{eq:A.50}).
This gives the following
\begin{equation}\label{eq:4.14}
    \mathcal{G} =
    (4 \pi T)^{2 i \lambda} \,
    \frac{\Gamma(- 2 i \lambda) \,
    \Gamma(\tfrac{1}{2} + i \lambda - i eQ) \,
    \Gamma \left( \tfrac{1}{2} + i \lambda -
    2 i F + i eQ \right)}
    {\Gamma(+ 2 i \lambda) \,
    \Gamma(\tfrac{1}{2} - i \lambda - i eQ) \,
    \Gamma \left( \tfrac{1}{2} - i \lambda -
    2 i F + i eQ \right)} \, .
\end{equation}
The frequency-independent part of this function can be rewritten as follows
\begin{equation}\label{eq:4.15}
    \mathcal{G} =
    |\zeta_1| \, e^{i \phi} \,
    T^{2 i \lambda} \,
    \frac{\Gamma \left( \tfrac{1}{2} + i \lambda -
    2 i F + i eQ \right)}
    {\Gamma \left( \tfrac{1}{2} - i \lambda -
    2 i F + i eQ \right)} \, .
\end{equation}
where $|\zeta_1|$ is the same as in equation \eqref{eq:2.31} and $\phi$ is given by
\begin{equation}
    e^{i \phi} =
    \left( 4 \pi \right)^{2 i \lambda} \,
    \frac
    {\Gamma \left( - 2 i \lambda \right)}
    {\Gamma \left( + 2 i \lambda \right)} \,
    \frac
    {\Gamma \left( \tfrac{1}{2} + i \lambda - i eQ \right)}
    {|\Gamma \left( \tfrac{1}{2} + i \lambda - i eQ \right)|}
    \frac
    {|\Gamma \left( \tfrac{1}{2} - i \lambda - i eQ \right)|}
    {\Gamma \left( \tfrac{1}{2} - i \lambda - i eQ \right)} \, .
\end{equation}
One could calculate a spectral density from this Green's function, but it would not give the $\nu \to i \lambda$ continuation of the standard quantization spectral density \eqref{eq:3.41}.
In particular, it would not satisfy the positivity property given by equation \eqref{eq:3.29}.
This can be seen directly from equation \eqref{eq:4.14} - setting $\omega = \omega_\text{c}$ does not give a number without an imaginary part and thus $\rho(\omega_\text{c}) \neq 0$.
This is a reflection of the fact that this quantization does not yield a unitary theory and thus it cannot reproduce the spectrum found in \ref{ss:spb}.

Before moving on, let us mention that this Green's function has been written down in \cite{Faulkner:2009wj} (but not for the purpose of black hole emission).
Furthermore, \cite{Anninos:2019oka} also studied quantization below the BF bound, but mostly focused on global AdS$_2$.

Let us now compute the retarded Green's function of the unitary theory defined by the boundary condition \eqref{eq:4.3}.
It can be written in terms of the boundary source and response using equation \eqref{eq:3.27} as follows
\begin{equation}
    G_\theta =
    - i \lambda
    \frac
    {\alpha_\omega + e^{i \theta} \beta_\omega}
    {\alpha_\omega - e^{i \theta} \beta_\omega} \, .
\end{equation}
This can further be written in terms of the non-unitary $\mathcal{G}$ as follows
\begin{equation}\label{eq:4.18}
    G_\theta =
    - i \lambda
    \frac
    {1 + e^{i \theta} \mathcal{G}}
    {1 - e^{i \theta} \mathcal{G}} \, .
\end{equation}
Since $\theta$ is yet to be specified, we can eliminate the phase $\phi$ from $\mathcal{G}$ by redefining $\theta$ and  as follows
\begin{equation}
    \theta \to
    \theta - \phi \, .
\end{equation}

From the Green's function, the following spectral density is found using equation \eqref{eq:3.28}
\begin{equation}
    \rho_\theta =
    2 \lambda \,
    \frac
    {|\mathcal{G}|^2 - 1}
    {\ |1 - e^{i \theta} \mathcal{G} |^2} \, .
\end{equation}
Using equation \eqref{eq:4.15}, this simplifies to the following spectral density of our boundary theory below the BF bound\footnote{To calculate this, note that
\begin{equation}\label{eq:4.21}
    |\mathcal{G}|^2 =
    \frac
    {\cosh \pi (eQ + \lambda) \,
    \cosh \pi (2F - eQ + \lambda)}
    {\cosh \pi (eQ - \lambda) \,
    \cosh \pi (2F - eQ - \lambda)} \, ,
\end{equation}
which implies
\begin{equation}\label{eq:4.22}
    |\mathcal{G}|^2 - 1 =
    \frac
    {\sinh 2 \pi \lambda \,
    \sinh 2 \pi F}
    {\cosh \pi (eQ - \lambda) \,
    \cosh \pi (2 F - eQ - \lambda)} \, .
\end{equation}}
\begin{equation}\label{eq:4.23}
    \rho_\theta =
    \mathcal{N}_1 \,
    \frac{| \Gamma( \frac{1}{2} +
    i\lambda-2iF+ieQ) |^2}
    { \ \left|
    1 +
    |\zeta_1| \,
    e^{i \theta} \,
    T^{2 i \lambda} \,
    \frac{\Gamma(\frac{1}{2}+ i\lambda - 2iF + ieQ)}
    {\Gamma(\frac{1}{2} - i\lambda - 2iF + ieQ)}
    \right|^2} \,
    2 \sinh 2 \pi F \, ,
\end{equation}
where $\mathcal{N}_1$ and $|\zeta_1|$ are the same constants from equations \eqref{eq:2.30} and \eqref{eq:2.31}.
Note that this function does satisfy the spectral function positivity property, equation \eqref{eq:3.29}.
Also note that the units of $e^{i \theta}$ match the inverse units of $T^{2 i \lambda}$ giving a unitless combination as before, but unlike the $g$-deformed theory from the previous section, lowering $T$ does not remove this term.
This reflects the fact that this theory is not a deformation of an IR CFT.
Furthermore, the spectral density is invariant under rescaling $\theta \to \theta + 2 \pi $, which is the discrete scale invariance mentioned earlier.

Similarly to what we had in the $g$-deformed theory, the source and response can be rescaled, but in this case by a phase.
This would introduce a phase into the denominator of equation \eqref{eq:4.23} which could be reabsorbed into $\theta$.
What this rescaling cannot do is change the modulus of $\mathcal{G}$ \eqref{eq:4.15} and thus the constant $|\zeta_1|$ in the spectral density is a prediction of this theory.
Furthermore, and unlike the theories above the BF bound, this implies that the overall normalization $\mathcal{N}_1$ is also fixed and a prediction of this theory.
Notice that if $\mathcal{G}$ were rescaled, the calculation in equations \eqref{eq:4.21} and \eqref{eq:4.22} would not work and the $\sinh 2 \pi F$ function would not be obtained, which is what makes the spectral density satisfy the positivity equation \eqref{eq:3.29}.

\subsection{Resolution of instabilities}\label{ss:inst}

Let us turn to the instabilities of this theory.
As we mentioned earlier, a discrete set of complex frequencies is found for every $\theta$.
They show up as poles of the retarded Green's function in the upper half of the complex $\omega$-plane.
This translates into the condition that the denominator of equation \eqref{eq:4.18} be zero
\begin{equation}
    1 - e^{i \theta} \mathcal{G} = 0 \, .
\end{equation}
There is no analytic expression for all solutions to this equation, but there is one for frequencies that are large.
Taking $|F| \gg 1$ in this equation and using Stirling's approximation, we find
\begin{equation}\label{eq:4.25}
    1 - |\zeta_1| \, (- 2 i \, T F)^{2 i \lambda} =
    0 \, .
\end{equation}
It turns out that all the poles sit on the same ray in the complex frequency plane.
To find them, let us set $F = |F| e^{i \chi}$, where $\chi$ is the angle of this ray.
Plugging this into equation \eqref{eq:4.25} and taking the modulus gives
\begin{equation}
    \chi =
    \frac{\pi}{2} + \frac{1}{2 \lambda} \,\ln |\zeta_1| \, .
\end{equation}
Therefore, the angle depends on the prefactor constant $|\zeta_1|$, which we said was a definite prediction of this theory, i.e., it cannot be rescaled.
From equation \eqref{eq:2.31} we can see that
\begin{equation}
    0 <
    \ln |\zeta_1| <
    + \pi \lambda \, ,
\end{equation}
which implies
\begin{equation}
    \tfrac{\pi}{2} < \chi < \pi \, .
\end{equation}
Therefore, the poles sit in the upper half complex frequency plane and are thus true instabilities.
These poles have been discussed before by \cite{Faulkner:2009wj}.

As a result, the spectral density \eqref{eq:4.23} is not given by just the imaginary part of $G_\theta$, but instead would have additional contributions from these poles\footnote{The derivation of equation $\rho = 2 \, \text{Im} \, G$ relies on the fact that there are no poles in the upper-half complex $\omega$ plane, i.e. no instabilities. See appendix \ref{app:corr} for how this equation is derived.}.
Since the spectral density will be used in the golden rule to determine the decay rate, the existence of these instabilities would be a problem.

What saves us is that the golden rule is only the first term in a perturbative expansion.
In the next section, we will resum this series and obtain the radiation-corrected (or the dressed) Green's function and resulting spectral density of the boundary theory, which will turn out to no longer have these instabilities.
In fact, we know what the correction in the denominator will look like, as it must match the Hawking emission spectrum below the BF bound, equation \eqref{eq:2.29}.
Therefore, it will have an additional factor of $|\zeta_2|$, which can be found in equation \eqref{eq:2.31}.
As a result, the poles now sit on the angle 
\begin{equation}
    \chi' =
    \frac{\pi}{2} +
    \frac{1}{2 \lambda} \,
    \ln |\zeta_1| \, |\zeta_2| \, .
\end{equation}
From equation \eqref{eq:2.21} we can see that
\begin{equation}
    \pi \lambda <
    \ln |\zeta_2| <
    2 \pi \lambda \, .
\end{equation}
Therefore,
\begin{equation}
    \pi \lambda <
    \ln |\zeta_1| \, |\zeta_2| <
    3 \pi \lambda \, ,
\end{equation}
which implies
\begin{equation}
    \pi < \chi' < 2 \pi \, .
\end{equation}
This explicitly shows that the poles leave the upper half plane once the corrections from radiation are accounted for in the boundary theory Green's function.

Physically, the following happens.
By imposing the boundary condition \eqref{eq:4.3}, we trap waves in the AdS$_2$ region.
The instabilities describe the tendency of any wave that is produced in this region to grow indefinitely.
From the four-dimensional view, we know that no waves are trapped in the near-horizon region and instead they leak out (the transmission coefficient is not zero).
Therefore, once the unstable theory in the near-horizon region is coupled to the radiation in the far region, the interaction allows waves to leak through the AdS$_2$ boundary, which results in the instability being removed.
This shows that the instability is only an artifact of imposing the boundary condition \eqref{eq:4.3} which was needed to obtain a well-defined theory, and is removed as soon as the theory is coupled to the outside.

\section{Emission spectrum from holography}\label{sec:eshol}

We have defined near-horizon boundary theories, both above and below the BF bound, that describe the dynamics inside of this region.
The near theory is coupled to the theory in the far region, which is just the quantum field in the curved black hole background.
Since the near-horizon theory sits in an excited thermal state, the coupling to the far region causes it to decay.
As a result, far field quanta are produced, which at asymptotic infinity manifest as Hawking radiation.
In this way, the process of Hawking emission is rewritten into the process of a thermally excited quantum system decaying due to its coupling to an external quantum field.

To compute the decay rate for this process, perturbation theory is used.
Above the BF bound, the interaction is small and thus first-order perturbation theory is sufficient for determining the leading order term in the decay rate.
Below the BF bound, we will find that this is not the case, instead the perturbation series will have to be resummed to all orders.

\subsection{The golden rule}\label{ss:gold}

The interaction between the near-horizon boundary system and the far field is given by holographic coupling
\begin{equation}
    H_\text{int} =
    - \left(
    \mathcal{O^\dagger} \, J +
    \mathcal{O} \, J^\dagger
    \right) \, .
\end{equation}
The source operator $J$, which in this section we will also simply refer to as the radiation operator, is the far field quantum operator evaluated at the boundary between the near and far regions, i.e., at the AdS$_2$ boundary (see appendix \ref{app:farqft} for a precise definition).
The rate of a system starting in a higher energy state $E$ to transition to a lower state $E - \omega$ by emitting a quantum of energy $\omega$ into the vacuum at first order in perturbation is given by Fermi's golden rule
\begin{equation}
    \frac{d\Gamma}{d\omega} \bigg|_\text{vac} =
    2 \pi \,
    \left| \langle E - \omega
    | \mathcal{O}
    | E \rangle \right|^2 \,
    \left| \langle \omega
    | J
    | 0 \rangle \right|^2 \, .
\end{equation}
For a system that starts in a thermal state, but still radiates into the vacuum, this is replaced by the following
\begin{equation}\label{eq:5.3}
    \frac{d\Gamma}{d\omega} =
    \int_{-\infty}^{+\infty} dt \,
    e^{i \omega t} \,
    \langle \mathcal{O}^\dagger(0) \,
    \mathcal{O}(t) \rangle_\text{th} \,
    \left| \langle \omega
    | J
    | 0 \rangle \right|^2 \, ,
\end{equation}
where the first factor is the frequency-domain thermal lesser Wightman correlation function of the boundary theory.
This correlator can be written in terms of the boundary spectral density as follows (see equation \eqref{eq:B.18} in appendix \ref{app:corr})
\begin{equation}
    W =
    \frac
    {\rho_\text{bnd}}
    {e^{(\omega - \omega_\text{c}) / T} - 1} \, .
\end{equation}
Furthermore, the radiation matrix element in \eqref{eq:5.3} can be written in terms of the vacuum spectral density of the radiation field operator (see equation \eqref{eq:B.13} in the appendix)
\begin{equation}
    \rho_\text{rad} =
    2 \pi \,
    \left| \langle \omega
    | J
    | 0 \rangle \right|^2 \, .
\end{equation}
These two equations allow us to rewrite the thermal transition rate as follows
\begin{equation}\label{eq:5.6}
    \frac{d\Gamma}{d\omega} =
    \frac{1}{2 \pi} \,
    \frac
    {\rho_\text{bnd} \, \rho_\text{rad}}
    {e^{(\omega - \omega_\text{c}) / T} - 1} \, ,
\end{equation}
which gives it a structure that is more analogous to Hawking's formula \eqref{eq:2.21}.

Let us apply this to emission above the BF bound.
The boundary theory is the CFT obtained by standard quantization in subsection \ref{ss:stq}.
There we found its spectral density to be
\begin{equation}\label{eq:5.7}
    \rho_0 =
    \mathcal{N}_1 \,
    T^{2 \nu} \,
    \left|
    \Gamma \left( \tfrac{1}{2} + \nu
    - 2 i F + i e Q \right)
    \right|^2 \,
    2 \sinh 2 \pi F \, .
\end{equation}
The spectral density of the far-field operator $J$ has been found in appendix \ref{app:farqft} to be
\begin{equation}\label{eq:5.8}
    \rho_\text{rad}
    =
    2 \pi \,
    \mathcal{N}_2 \,
    (r_+ k)^{2 \nu} \,
    r_+^{2 \nu} \, .
\end{equation}
Combining these densities into equation \eqref{eq:5.6}, we find the following emission rate
\begin{equation}\label{eq:5.9}
    \frac{d\Gamma}{d\omega} =
    \mathcal{N}_1 \, \mathcal{N}_2 \,
    (r_+ k)^{2 \nu} \,
    (r_+ T)^{2 \nu} \,
    \left| \Gamma( \tfrac{1}{2} +
    \nu-2iF+ieQ) \right|^2 \,
    e^{- 2 \pi F} \, .
\end{equation}
which exactly matches the rate obtained from Hawking's formula \eqref{eq:2.27} in subsection \ref{ss:spa}.

Before moving on, let us comment on how the far-field is usually treated.
Usually, only the frequency-dependent part of the radiation spectral density is written down, which has the same frequency dependence as in flat space, where it is known.
Once the emission rate is determined, the proportionality constant is then determined by comparing to the Hawking formula.
In appendix \ref{app:farqft}, we calculated the exact proportionality constant in the spectral density and thus equation \eqref{eq:5.9} represents a full derivation of the emission spectrum.
For radiation below the BF bound, determining this constant is more involved, as we explain in appendix \ref{app:farqft} and thus we will determine it by matching the to Hawking formula.

Furthermore, the exact normalization of the boundary operator is arbitrary.
A different choice would rescale the boundary correlators and spectral density.
Any rescaling of the boundary operator would result in the inverse rescaling of the source operator such that equation \eqref{eq:5.9} remains unchanged.
As a result, equations \eqref{eq:5.7} and \eqref{eq:5.8} can appear with different normalization in the literature.
In this work, the normalization of the boundary operator was defined by equation \eqref{eq:3.31} with respect to the AdS$_2$ $z$-coordinate \eqref{eq:3.1}.
Near the boundary, this coordinate does not know whether or not $T=0$ and thus it is the same standard normalization used when calculating CFT correlators in the Poincare patch.

\subsubsection*{First attempt at spectrum below the BF bound}

For emission below the BF bound, the boundary spectral density was found in subsection \ref{ss:corr} to be given by equation \eqref{eq:4.23}.
Once this is plugged into the golden rule, the following is found
\begin{equation}\label{eq:5.10}
    \frac{d\Gamma}{d\omega} =
    \frac{\rho_\text{rad}}{2 \pi} \,
    \mathcal{N}_1 \,
    \frac{\left| \Gamma( \frac{1}{2} +
    i\lambda-2iF+ieQ) \right|^2}
    { \ \left|
    1 +
    |\zeta_1| \,
    e^{i \theta} \,
    T^{2 i \lambda} \,
    \frac{\Gamma(\frac{1}{2}+ i\lambda - 2iF + ieQ)}
    {\Gamma(\frac{1}{2} - i\lambda - 2iF + ieQ)}
    \right|^2} \,
    e^{- 2 \pi F} \, .
\end{equation}
Note that no matter what is taken for the radiation spectral density, a matching cannot be obtained with the rate found using Hawking's formula, equation \eqref{eq:2.29}.
While the radiaton can fix the $\mathcal{N}_2$ constant, the $|\zeta_2|$ cannot be reproduced in first order perturbation, instead we will need to resum the perturbation series.

Equations \eqref{eq:5.9} and \eqref{eq:5.10} show why first-order perturbation theory is sufficient above the BF bound but not below.
The interaction Hamiltonian does not have an explicit coupling constant.
Furthermore, the boundary operator $\mathcal{O}$ and the source $J$ can be rescaled, so neither can be claimed to be small on its own.
Therefore, we should check whether the final rate itself has a small parameter.
Above the BF bound, this parameter is $r_+ T$, which is small for a near-extremal black hole.
Below the BF bound, this parameter is not present as an overall prefactor.
All the other constants and functions in \eqref{eq:5.10} are order one for $\omega - \omega_\text{c} \lesssim T $ and thus the rate is not a small quantity.
%

\subsection{Series resummation above the BF bound}\label{ss:resuma}

%
The equations of motion for the operators can be solved to all orders in the perturbation and the dressed operators can be written in terms of the free operators as the standard Dyson sum over two-point functions and interaction vertices.
Given the simple structure of the interaction Hamiltonian, this sum can be exactly performed.
The derivation is no different from what one would do for an atom-radiation system.
This results in the following equation for the frequency-domain two-point retarded correlator and its spectral density
\begin{equation}\label{eq:5.11}
    G^{\text{(dressed)}}_\text{bnd} =
    \frac{G_\text{bnd}}
    {|1 - D_\text{rad} \, G_\text{bnd} |^2} \, ,
    \qquad
    \rho^{\text{(dressed)}}_\text{bnd} =
    \frac{\rho_\text{bnd}}
    {|1 - D_\text{rad} \, G_\text{bnd} |^2} \, ,
\end{equation}
where $D_\text{rad}$ is the radiation field retarded correlation function given by
\begin{equation}
    D_\text{rad} =
    i
    \int_{-\infty}^{+\infty} d t \, e^{i \omega t} \,
    \theta(t) \,
    \langle [\psi^\dagger(t), \psi(0)] \rangle_\text{vac} \, .
\end{equation}
Furthermore, the golden rule \eqref{eq:5.6} to all orders in the perturbation amounts to replacing the boundary correlation function and spectral density by those that are dressed by radiation as follows
\begin{equation}\label{eq:5.13}
    \frac{d\Gamma}{d\omega} =
    \frac{1}{2 \pi} \,
    \frac
    {\rho_\text{bnd}^{\text{(dressed)}} \, \rho_\text{rad}}
    {e^{(\omega - \omega_\text{c}) / T} - 1} \, .
\end{equation}

Let us first apply this to emission above the BF bound, to obtain the leading-order low-temperature correction to the rate from the previous subsection.
The boundary theory is the $g$-deformed CFT obtained in subsection \ref{ss:deform}. There we found its spectral density to be
\begin{equation}\label{eq:5.14}
    \rho_{g} =
    \frac{\rho_0}
    {|1 - g \, G_0|^2} \, .
\end{equation}
To obtain the dressed spectral density, note that the denominator in equation \eqref{eq:5.11} simplifies as follows
\begin{equation}\label{eq:5.15}
    \frac{1}{|1 - D \, G_g |^2} =
    \frac
    {|1 - g \, G_0|^2}
    {\left| 1 -
    (g + D) \, G_0 \right|^2} \, ,
\end{equation}
where we have dropped the ``$\text{rad}$'' from $D$.
Furthermore, let us introduce the following quantity which we will refer to as the radiative correction factor
\begin{equation}\label{eq:5.16}
    \eta = \frac{g + D}{g} \, .
\end{equation}
Combining equations \eqref{eq:5.14}, \eqref{eq:5.15} and \eqref{eq:5.16} into the equation for the dressed spectral density \eqref{eq:5.11}, we find the following
\begin{equation}\label{eq:5.17}
    \rho_{g}^\text{(dressed)} =
    \frac{\rho_0}
    {|1 - g \, \eta \, G_0|^2} \, .
\end{equation}
Comparing the free and dressed densities, we see that the summation amounts to inserting the radiation factor $\eta$ into the free density.
This equation reduces to the free density once the radiation is set to zero $D=0$.

Let us take the following form for the radiation $\eta$ factor
\begin{equation}\label{eq:5.18}
    \eta \propto
    (r_+ k)^{2 \nu} \,
    e^{i \psi_2} \, .
\end{equation}
In principle, this could be exactly calculated just as we did $\rho_\text{rad}$, but the shorter route is to guess it based on what is expected in the final rate.
The real proportionality constant can be chosen so that it gives equation \eqref{eq:5.8} when we use
\begin{equation}
    \rho_\text{rad} =
    2 \, \text{Im} \, D =
    \frac{2}{g} \, \text{Im} \, \eta \, .
\end{equation}
Once the proportionality constant has been chosen, it will also produce an additional prefactor in the denominator of the spectral density, but as we said before, this can just be absorbed into the scale $g$.
The radiation density \eqref{eq:5.8} and the dressed boundary density \eqref{eq:5.17} with $\eta$ given by \eqref{eq:5.18} can all be combined into the resummed transition rate \eqref{eq:5.13}, which results in the following emission rate
\begin{equation}\label{eq:5.20}
    \frac{d\Gamma}{d\omega} =
    \mathcal{N}_1 \, \mathcal{N}_2 \,
    (r_+ k)^{2 \nu} \,
    (r_+ T)^{2 \nu} \,
    \frac{\left| \Gamma( \frac{1}{2} +
    \nu - 2iF + i eQ) \right|^2 }
    { \ \left| 1 +
    e^{i (\psi_1 + \psi_2)} \,
    (r_+ k)^{2 \nu} \,
    g \,
    T^{2 \nu}
    \frac{\Gamma(\frac{1}{2}+ \nu - 2iF + i eQ)}
    {\Gamma(\frac{1}{2}- \nu - 2iF + i eQ)} \right|^2 } \,
    e^{- 2 \pi F} \, .
\end{equation}
This exactly agrees with the Hawking emission rate \eqref{eq:2.23} if we make the following identification
\begin{equation}
    \frac{1}{\omega_*^{2 \nu}} \leftrightarrow
    g \, .
\end{equation}
Therefore, the boundary deformation scale $g$ corresponds to the four-dimensional bulk scale $\omega_*$.
Note that the only effect of the radiation was to provide the phase $\psi_2$ in this equation, which was not present in the boundary theory.
%

\subsection{Series resummation below the BF bound}\label{ss:resumb}

%
Let us now turn to the spectrum below the BF bound.
The boundary theory is the $\theta$-theory defined in section \ref{sec:bndthb}.
There we found its spectral density to be
\begin{equation}\label{eq:5.22}
    \rho_\theta =
    2 \lambda \,
    \frac{|\mathcal{G}|^2 - 1}
    {|1 - e^{i \theta} \, \mathcal{G}|^2} \, .
\end{equation}
To obtain the dressed boundary spectral density for this theory, note that the denominator in equation \eqref{eq:5.11} simplifies as follows
\begin{equation}\label{eq:5.23}
    \frac{1}{ |1 - D \, G_\theta |^2 } =
    \frac{1}{|1 - i \lambda \, D|^2} \,
    \frac{|1 - e^{i \theta} \mathcal{G}|^2}
    {\left| 1 +
    \frac
    {1 + i \lambda \, D}
    {1 - i \lambda \, D} \,
    e^{i\theta} \mathcal{G} \right|^2} \, .
\end{equation}
As before, let us introduce a radiative correction factor as follows
\begin{equation}\label{eq:5.24}
    \eta =
    \frac{1 + i \lambda \, D}
    {1 - i \lambda \, D} \, .
\end{equation}
In the previous subsection, we found that above the BF bound $\eta$ and $D$ had a simple linear relationship (equation \eqref{eq:5.16}).
Below the BF bound this is not case.
We will find it convenient to write all equations in terms of $\eta$ and not $D$.
Therefore, inverting equation \eqref{eq:5.24} we find
\begin{equation}\label{eq:5.25}
    D =
    - \frac{i}{\lambda} \,
    \frac{\eta - 1}{\eta + 1}
\end{equation}
As a result, the first factor in equation \eqref{eq:5.23} can be rewritten as follows
\begin{equation}\label{eq:5.26}
    \frac{1}{ |1 - D \, G_\theta |^2 } =
    \frac{|1 + \eta|^2}{4} \,
    \frac{|1 - e^{i \theta} \mathcal{G}|^2}
    {\left| 1 +
    \eta \,
    e^{i\theta} \mathcal{G} \right|^2} \, .
\end{equation}
Combining equations \eqref{eq:5.22} and \eqref{eq:5.26} into \eqref{eq:5.11}, we find the following dressed spectral density
\begin{equation}\label{eq:5.27}
    \rho_\theta^\text{dressed} =
    \frac{|1 + \eta|^2}
    {4}
    \left[
    2 \lambda \,
    \frac{|\mathcal{G}|^2 - 1}
    {|1 + \eta \, e^{i\theta} \mathcal{G}|^2}
    \right]\, .
\end{equation}
Comparing the free \eqref{eq:5.22} and dressed \eqref{eq:5.27} densities, we see that the summation amounts to both inserting the $\eta$ factor into the free density, but also rescaling by a prefactor.

The radiation spectral density can be found from the retarded Green's function using $\rho_\text{rad} = 2 \, \text{Im} \, D$.
Using equation \eqref{eq:5.25}, this can also be written in terms of the $\eta$ factor.
The following is found
\begin{equation}\label{eq:5.28}
    \rho_\text{rad} =
    2 \, \text{Im} [D] =
    \frac{2}{\lambda} \,
    \frac{1 - |\eta|^2}{|1 + \eta|^2} \, .
\end{equation}

The radiation density \eqref{eq:5.28} and the dressed boundary density \eqref{eq:5.27} can be combined into the summed decay rate \eqref{eq:5.13}, which results in an equation for the emission rate written in terms of the $\eta$ factor
\begin{equation}\label{eq:5.29}
    \frac{d\Gamma}{d\omega} =
    \frac{1 - |\eta|^2}{4 \pi \lambda}
    \left[
    2 \lambda \,
    \frac
    {|\mathcal{G}|^2 - 1}
    {|1 + \eta \, e^{i\theta} \mathcal{G}|^2}
    \right] \, .
\end{equation}
As we did in the previous subsection, we will have to guess the form of the far-field Green's function, or specifically the $\eta$ factor to match the Hawking emission spectrum.
Since $\eta$ appears in the denominator of the spectral density, it should account for the discrepancy between it and the full Hawking emission spectrum \eqref{eq:2.29}.
Therefore, we take
\begin{equation}\label{eq:5.30}
    \eta =
    |\zeta_2| \,
    (r_+ k)^{2 i \lambda} 
    \, .
\end{equation}
Note that this choice results in the following value for the first factor in equation \eqref{eq:5.29}
\begin{equation}\label{eq:5.31}
    \frac{1 - |\eta|^2}{4 \pi \lambda} =
    \frac{1 - |\zeta_2|^2}{4 \pi \lambda} =
    \mathcal{N}_2 \, .
\end{equation}
As a result, the following resummed thermal transition rate is found for our boundary theory below the BF bound
\begin{equation}\label{eq:5.32}
    \frac{d\Gamma}{d\omega} =
    \mathcal{N}_1 \, \mathcal{N}_2 \,
    \frac{\left| \Gamma( \frac{1}{2} +
    i\lambda-2iF+ieQ) \right|^2}
    { \ \left|
    1 +
    |\zeta_1| \, |\zeta_2| \,
    (r_+ k)^{2 i \lambda} \,
    e^{i \theta} \,
    T^{2 i \lambda} \,
    \frac{\Gamma(\frac{1}{2}+ i\lambda - 2iF + ieQ)}
    {\Gamma(\frac{1}{2} - i\lambda - 2iF + ieQ)}
    \right|^2} \,
    e^{- 2 \pi F} \, .
\end{equation}
This is our main result.
It exactly matches the Hawking emission rate \eqref{eq:2.29} if the $\theta$ scale that defines the boundary theory is identified with the $\omega_*$ scale of the four-dimensional bulk theory as follows
\begin{equation}
    \frac{1}{\omega_*^{2 i \lambda}} \leftrightarrow
    e^{i \theta} \, .
\end{equation}
Notice that equation \eqref{eq:5.31} represents a strong consistency check - while we got to choose $\eta$ such that the denominator matched the $|\zeta_2|$ in the Hawking rate, that choice then further determined the prefactor, which in the Hawking rate is equal to $\mathcal{N}_2$.
Equation \eqref{eq:5.31} shows that the choice of $|\zeta_2|$ does indeed reproduce $\mathcal{N}_2$.

The derivation of equation \eqref{eq:5.32} would have been more first-principles if we had exactly derived the radiation $\eta$ \eqref{eq:5.30} as we did $\rho_\text{rad}$ \eqref{eq:5.8} for the transition rate above the BF bound.
At the end of appendix \ref{app:farqft}, we give a sketch of how this would be done.
We also mention that this calculation is completely independent of the boundary theory and only happens in the far field.
It is also usually skipped in the literature and guessed such that it matches the Hawking emission rate.


\section{Discussion}\label{sec:disc}

Let us point out the main similarities and differences between the holographic derivation of the two emission rates \eqref{eq:2.23} and \eqref{eq:2.29}.
Above the BF bound, the undeformed CFT can only reproduce the leading order in $r_+ T$ part of the spectrum \eqref{eq:2.23}.
Once the $g$ deformation is turned on, the denominator of that equation is reproduced, which is a correction in $r_+ T$, but the $\psi_2$ constant is missed.
This requires resumming the perturbation series (or going to second order in the perturbation).
Below the BF bound, the $\theta$ theory gives the denominator of the spectrum \eqref{eq:2.29}, but the $|\zeta_2|$ constant is not reproduced, which requires resumming the perturbation series.
A different choice of $g$ cannot reproduce $e^{i \psi_2}$ as it is real, and a different choice of $e^{i \theta}$ cannot reproduce $|\zeta_2|$ as it is a phase.
Furthermore, rescaling the operator above the BF bound rescales the denominator Green's function by a modulus, which again cannot reproduce $\psi_2$, and similarly rescaling the operator above the BF bound rescales the denominator by a phase.
Therefore, the treatment of the two sides of the BF bound is in many ways parallel.
The main difference comes from the fact that the theory below the BF bound is not a deformation of a unitary theory, so there is no term that is leading order in $r_+ T$, i.e., $e^{i \theta}$ cannot be turned off as we could with $g$ above the BF bound.

\subsubsection*{Extension to Kerr radiation}

This work focused on a charged scalar in the background of a near-extremal Reissner--Nordstr\"om black hole.
This procedure can be extended to Kerr (and Kerr--Newman) radiation as follows.
The four-dimensional wave equation for scalar, vector and gravitational radiation can be separated into a radial wave equation and an equation for the spin-weighted spheroidal harmonic special functions \cite{Teukolsky:1973,Press:1973,Teukolsky:1974}.
The radial equation can be solved by separating into a near-horizon and far regions, and matching in an overlapping region \cite{Starobinskii:1973a,Starobinskii:1973b}.
The near-horizon region is the near-horizon extremal Kerr (NHEK) spacetime of \cite{Bardeen:1999}.
The wave equation in this spacetime takes the same form as that of a charged scalar in AdS$_2$ with the charge and mass determined by the angular momentum mode numbers and spheroidal eigenvalues \cite{Bardeen:1999,Dias:2009}.
Based on this, the dynamics in the near-horizon region can be captured by correlation functions in a boundary theory, just as in the case of Reissner--Nordstr\"om.
In the context of the Kerr/CFT correspondence \cite{Guica:2008}, which proposes a specific boundary theory, the emission spectra above the BF bound were derived in \cite{Bredberg:2009,Cvetic:2009jn,Hartman:2009} (See also \cite{Dias:2007nj} for a microscopic interpretation of this work.).
Specifically in \cite{Bredberg:2009}, the emission spectra for modes above the BF bound were reproduced using boundary correlators.
Modes below the BF bound were only discussed and the full emission rate was not reproduced.
This work also suggested that below the BF bound, going beyond first-order perturbation theory would be necessary.
In future work, we hope to revisit Kerr radiation below the BF bound.

\subsubsection*{Incorporating Schwarzian corrections}

One could argue that the AdS$_2$ boundary theory was not necessary and that the whole derivation could have been carried out simply by coupling a bulk theory in the near-horizon region to one in the far region.
In fact, this procedure is completely general and does not even require an AdS spacetime.
One could take a quantum field in a region of space that is split into two halves, impose a vanishing flux condition in each half to ensure unitarity and set up a coupling at the boundary of the two halves to mediate their interaction.
While this is true, our goal here was to show that one can in fact define a boundary theory with well-behaved correlators, which end up reproducing the correct emission spectra, despite the professed difficulties such as the absence of an obvious choice of source versus response, the appearance of instabilities, etc.
Such a theory can then be used as a basis for building a theory that goes beyond the semi-classical dynamics captured by the AdS$_2$ bulk.

The theory that we have in mind and that we hope to explore below the BF bound in the near future is the 2D JT gravity (see \cite{Mertens:2022} for a review).
Above the BF bound and at temperatures that are lower than a certain quantum scale, conformal symmetry breaking generates strongly-coupled boundary fluctuation modes known as the Schwarzian modes.
These modes enter the boundary correlation functions of operators corresponding to bulk matter fields, resulting in interesting corrections at low temperatures.
At temperatures above the breakdown scale, these corrections vanish, conformal symmetry is restored, and the correlators of CFT$_1$ are recovered.
These correlators have been used to predict novel quantum effects in the spectra of neutral and charged radiation above the BF bound in \cite{Bai:2023,Brown:2024,Maulik:2025,Emparan:2025a,Biggs:2025,Lin:2025,Emparan:2025b,Betzios:2025,Rakic:2025svg,Luo:2026epp,Emparan:2026glk}.
We would like to extend the study of Schwarzian-corrected correlators below the BF bound (this has recently also been discussed in \cite{Turiaci:2026gtl}).
To this end, we formulate the following set of questions, which we hope to revisit in future research:
\begin{itemize}
    \item Can Schwarzian corrections to the correlation functions of operators below the BF bound be determined such that above the quantum scale they reduce to the correlator and spectral density found in this work (equations \eqref{eq:4.18} and \eqref{eq:4.23})?
    \item Above the BF bound, at low temperatures a quantum scale appears in the correlators that signals the breaking of conformal symmetry.
    Below the BF bound, we found that the conformal symmetry is replaced by discrete scale invariance.
    What is the faith of this symmetry once Schwarzian corrections are introduced?
    \item What do the Schwarzian-corrected correlators predict for the emission spectra of charged radiation below the BF bound?
    In particular, what is the faith of the ill-defined low-temperature limit of the spectrum below the BF bound that we found in subsection \ref{ss:spb} in equation \eqref{eq:2.44}?
\end{itemize}


\subsection*{Acknowledgements}

It is a pleasure to thank Mukund Rangamani for insightful comments on this work.
I was supported by funds from the University of California.

\appendix

\section{Wave equation in 4D and 2D}\label{app:weq}

In this appendix, we solve the wave equation, find the in-solution and determine from it the transmission coefficient.
We also solve the AdS$_2$ wave equation, find the solution that is ingoing at the horizon and from it determine the data needed for the boundary retarded correlation function.

\subsection{Solution of 4D equation via near-far matching}\label{appss:sol}


%
The wave equation for a charged scalar field in the Reissner--Nordstr\"om background is given by
\begin{equation}
    \left( D_\mu \, D^\mu -
    m^2 \, \right) \Phi =
    0 \, ,
    \qquad
    D_\mu =
    \nabla_\mu - i e A_\mu \, .
\end{equation}
We search for solutions to this equation that take the following form
\begin{equation}
    \Phi(t,r,\theta,\phi) =
    e^{- i (\omega - \omega_\text{c} ) t} \,
    R_{\omega \ell}(r) \,
    Y_{\ell m_\ell}(\theta,\phi) \, ,
    \qquad
    \omega_\text{c} =
    \frac{eQ}{r_+} \, .
\end{equation}
The function $R_{\omega \ell}$ satisfies the radial equation given by
\begin{equation}\label{eq:A.3}
    \frac{1}{r^2} \frac{d}{dr}
    \left( r^2 f \frac{dR}{dr} \right) +
    \left(
    \frac{\left( \omega  - \frac{e Q}{r} \right)^2}{f} -
    \frac{\ell (\ell + 1)}{r^2} -
    m^2
    \right) R =
    0 \, .
\end{equation}
We solve this equation by splitting spacetime into a near-horizon region and a far region. In each region, the radial equation simplifies into one that can be solved exactly in terms of special functions.

Starting with the near-horizon region, let us introduce the following coordinate
\begin{equation}
    r = r_+ + \delta r \, x \, ,
\end{equation}
with range $x \in [0, \infty)$, but staying within the approximation $\delta r \, x \ll r_+$, which requires $\delta r \ll r_+$, i.e., the black hole to be near-extremal.
Then, ignoring terms that are subleading in $\frac{\delta r \, x}{r_+}$ and taking $\omega - \omega_\text{c} \lesssim T$, the radial equation simplifies to the following hypergeometric equation
\begin{equation}\label{eq:A.5}
    \frac{d}{dx} \left(
    x (x + 1) \frac{dR}{dx} \right) +
    \left(
    \frac{\left( F + eQ x \right)^2}{x (x + 1)} -
    \ell (\ell + 1) -
    m^2
    \right) R =
    0 \, ,
\end{equation}
where $F$ is the frequency to temperature ratio given by \eqref{eq:2.22}.
In this subsection, we will not assume whether $\nu$, which can be found in equation \eqref{eq:2.17} is real or imaginary, i.e., whether we are above or below the BF bound, respectively.
Any solutions to this equation can be written as the following linear combination
\begin{equation}\label{eq:A.6}
    \begin{split}
        R =
        \sum_{\pm}
        \mathcal{A}_\pm \,
        R_{\pm}^\text{(near)} \, ,
    \end{split}
\end{equation}
where the two independent solutions can be written in terms of hypergeometric functions as follows
\begin{equation}\label{eq:A.7}
    R_{\pm}^\text{(near)} =
    x^{\pm i F} \,
    (1 + x)^{\mp i (F - eQ)} \,
    _{2}F_{1} \left(
    \tfrac{1}{2} - \nu \pm i eQ, \, 
    \tfrac{1}{2} + \nu \pm i eQ; \,
    1 \pm 2 i F; \,
    -x \right) \, .
\end{equation}
Note that near the horizon $x \ll 1$, the $x$ coordinate can be written in terms of the tortoise coordinate $r_*$ \eqref{eq:2.11} as follows
\begin{equation}
    x^{\pm i F} \sim
    e^{\pm i (\omega - \omega_\text{c}) r_*} \, .
\end{equation}
This implies the following behavior of these solutions at the horizon
\begin{equation}\label{eq:A.9}
    e^{- i (\omega - \omega_\text{c}) t} \,
    R_{\pm}^\text{(near)} \to
    e^{- i (\omega - \omega_\text{c}) (t \mp r_*)} \, .
\end{equation}
Therefore, the $+$ solution behaves as an outgoing wave at the horizon, and the $-$ solution is an ingoing wave.
Furthermore, at the boundary of the near-horizon region, i.e., at $x \gg 1$, these solutions behave as follows
\begin{equation}\label{eq:A.10}
    R_{\pm}^\text{(near)} \to
    \frac{\Gamma(+ 2 \nu) \,
    \Gamma(1 \pm 2iF)}
    {\Gamma(\frac{1}{2} + \nu \pm i eQ) \,
    \Gamma(\frac{1}{2} + \nu \pm i (2 F - eQ))} \,
    x^{- \frac{1}{2} + \nu} +
    \left( \nu \to - \nu \right) \, .
\end{equation}

Moving on to the far region, let us introduce the following coordinate
\begin{equation}
    r =
    r_+ + y \, ,
\end{equation}
with a range from $y \gg \delta r$ to $\infty$.
Ignoring terms that are subleading in $\frac{y}{\delta r}$, the radial equation simplifies to the following confluent hypergeometric equation
\begin{equation}
    \frac{d}{dy} \left(
    y^2 \frac{dR}{dy}\right) +
    \left(
    k^2 \, (r_+ + y)^2 -
    \ell (\ell + 1)
    \right) R =
    0 \, .
\end{equation}
Any solution to this equation can be written as follows
\begin{equation}\label{eq:A.13}
        R =
        \sum_{\pm} \, 
        \mathcal{B}_\pm \,
        R_{\pm}^\text{(far)} \, ,
\end{equation}
where the two independent solutions are given in terms of the Kummer function as follows
\begin{equation}
    R_{\pm}^\text{(far)} =
    y^{- \frac{1}{2} \pm \nu} \,
    e^{- i k y} \,
    M \left( \tfrac{1}{2} \pm \nu + i k r_+ , \,
    1 \pm 2 \nu, \,
    2iky \right) \, .
\end{equation}
At the boundary of the far region, i.e., at $y \ll \frac{1}{k}$, these solutions behave as follows
\begin{equation}\label{eq:A.15}
    R_{\pm}^\text{(far)} \to
    y^{- \frac{1}{2} \pm \nu} \, .
\end{equation}
For the reigon $y \ll \frac{1}{k}$ to exist, we must have $k  \delta r \ll 1$, which is always possible for low enough temperature.
At flat-space infinity, $y$ can be related to the tortoise coordinate $r_*$ \eqref{eq:2.11} as follows
\begin{equation}
    y \sim r_* \, .
\end{equation}
Each of these solutions contributes a term to both an ingoing and outgoing wave at infinity. At $y \gg \frac{1}{k}$, for the ingoing wave, we find the following asymptotic behavior 
\begin{equation}\label{eq:A.17}
    e^{-i (\omega - \omega_\text{c}) t} \, R \to
    \sum_{\pm} \,
    \mathcal{B}_\pm \,
    \frac{\Gamma(1 \pm 2 \nu)}
    {\Gamma(\tfrac{1}{2} \!\pm\! \nu \!-\! i k r_+)} \,
    (- 2 i k)^{- \frac{1}{2} \mp \nu - i k r_+} \,
    \frac{e^{- i k ( t + r_* )}}{r_*} \,
    e^{+ i k r_+ \ln y} \, .
\end{equation}
For the reflected wave we find
\begin{equation}
    e^{- i (\omega - \omega_\text{c}) t} \, R \to
    \sum_{\pm} \,
    \mathcal{B}_\pm \,
    \frac{\Gamma(1 \pm 2 \nu)}
    {\Gamma(\tfrac{1}{2} \!\pm\! \nu \!+ \!i k r_+)} \,
    (+ 2 i k)^{- \frac{1}{2} \mp \nu + i k r_+} \,
    \frac{e^{- i k (t - r_*)}}{r_*} \,
    e^{- i k r_+ \ln y} \, .
\end{equation}

\subsection{Transmission coefficient and emission spectrum}\label{appss:transm}

The full solutions consists of equations \eqref{eq:A.6} and \eqref{eq:A.13} and is defined by four constants $\mathcal{A}_\pm$ and $\mathcal{B}_\pm$.
To determine a unique solution, one of these is determined by specifying a boundary condition either at the horizon or at flat-space infinity.
Then, by matching the near solution to the far solution in an overlapping region, two more constants are eliminated.
This leaves one overall normalization, as should be the case for scattering solutions.

The in-solution is defined by the following boundary condition
\begin{equation}\label{eq:A.19}
    A_+ = 0 \, ,
    \qquad
    A_- = \mathcal{A} \, ,
\end{equation}
where we take $\mathcal{A}$ to be the overall wave normalization.
To match the functions in the near and far region, we need the $x \gg 1$ behavior of the near-horizon solution
\begin{equation}
    R \to
    \sum_{\pm} \,
    \mathcal{A} \,
    \frac{\Gamma(\pm 2 \nu) \,
    \Gamma(1 - 2iF)}
    {\Gamma(\frac{1}{2} \pm \nu - i eQ) \,
    \Gamma(\frac{1}{2} \pm \nu - 2 i F + i eQ)} \,
    x^{- \frac{1}{2} \pm \nu} \, ,
\end{equation}
and the $y \ll \frac{1}{k}$ behavior of the far solution
\begin{equation}
    R \to
    \sum_{\pm} \,
    \mathcal{B}_\pm \,
    y^{- \frac{1}{2} \pm \nu} \, ,
    \qquad
    y \ll \tfrac{1}{k} \, .
\end{equation}
For such an overlapping region to exist, again we need $\delta r \ll r_+$, i.e., near-extremality.
Matching these two solutions gives the remaining two constants
\begin{equation}\label{eq:A.22}
    \mathcal{B}_\pm =
    \frac{\Gamma(\pm 2 \nu) \,
    \Gamma(1 - 2iF)}
    {\Gamma(\frac{1}{2} \pm \nu - i eQ) \,
    \Gamma(\frac{1}{2} \pm \nu - 2 i F + i eQ)} \,
    \delta r^{\frac{1}{2}\mp \nu} \,
    \mathcal{A} \, .
\end{equation}
Thus, the entire in-solution only has one overall normalization constant $\mathcal{A}$.

For completeness, we give the definition of the up solution, which is found by requiring no ingoing wave at flat-space infinity, which through equation \eqref{eq:A.17} gives
\begin{equation}\label{eq:A.23}
    \sum_{\pm} \,
    \mathcal{B}_\pm \,
    \frac{\Gamma(1 \pm 2 \nu)}
    {\Gamma(\tfrac{1}{2} \pm \nu - i k r_+)} \,
    (- 2 i k)^{\mp \nu} =
    0 \, .
\end{equation}

Let us now determine the transmission amplitudes of the in-solution.
Using equation \eqref{eq:A.9} and comparing to \eqref{eq:2.14}, we find the transmitted wave to have the following amplitude
\begin{equation}\label{eq:A.24}
    r_+ \, \mathcal{A} \, .
\end{equation}
Then, the incident wave amplitude can be found from equation \eqref{eq:A.17} after plugging in the in-solution values of $\mathcal{B}_\pm$ \eqref{eq:A.22}.
This results in the following
\begin{equation}
    \sum_{\pm} \,
    \frac{\Gamma(\pm 2 \nu) \,
    \Gamma(1 \pm 2 \nu) \,
    \Gamma(1 - 2iF) }
    {\Gamma(\frac{1}{2} \pm \nu - i eQ) \,
    \Gamma(\tfrac{1}{2} \pm \nu - i k r_+) \,
    \Gamma(\frac{1}{2} \pm \nu - 2 i F + i eQ)} \,
    \delta r^{\frac{1}{2} \mp \nu} \,
    (- 2 i k)^{- \frac{1}{2} \mp \nu - i k r_+} \,
    \mathcal{A} \, .
\end{equation}
If we pull out the $+$ term of the sum, we find
\begin{equation}
    \frac{\Gamma(+ 2 \nu) \,
    \Gamma(1 + 2 \nu) \,
    \Gamma(1 - 2iF) }
    {\Gamma(\frac{1}{2} + \nu - i eQ) \,
    \Gamma(\tfrac{1}{2} + \nu - i k r_+) \,
    \Gamma(\frac{1}{2} + \nu - 2 i F + i eQ)} \,
    \delta r^{\frac{1}{2} - \nu} \,
    (- 2 i k)^{- \frac{1}{2} - \nu - i k r_+} \,
    \left( 1 + \mathcal{X} \right) \,
    \mathcal{A} \, ,
\end{equation}
where $\mathcal{X}$ is given by
\begin{equation}
    \mathcal{X} =
    \frac{\Gamma(- 2 \nu) \,
    \Gamma(1 - 2 \nu) \,
    \Gamma(\frac{1}{2} + \nu - i eQ) \,
    \Gamma(\tfrac{1}{2} + \nu - i k r_+) \,
    \Gamma(\frac{1}{2} + \nu - 2 i F + i eQ)}
    {\Gamma(+ 2 \nu) \,
    \Gamma(1 + 2 \nu) \,
    \Gamma(\frac{1}{2} - \nu - i eQ) \,
    \Gamma(\tfrac{1}{2} - \nu - i k r_+) \,
    \Gamma(\frac{1}{2} - \nu - 2 i F + i eQ)} \,
    (- 2 i k \delta r)^{+ 2 \nu} \, .
\end{equation}
Squaring gives the following 
\begin{equation}\label{eq:A.28}
    \frac{\delta r}{2 k} \,
    e^{- \pi k r_+} \,
    \left|
    \frac{\Gamma(+ 2 \nu) \,
    \Gamma(1 + 2 \nu) \,
    \Gamma(1 - 2iF) }
    {\Gamma(\frac{1}{2} + \nu - i eQ) \,
    \Gamma(\tfrac{1}{2} + \nu - i k r_+) \,
    \Gamma(\frac{1}{2} + \nu - 2 i F + i eQ)} \,
    (- 2 i k \delta r)^{- \nu} \,
    \right|^2
    |1 + \mathcal{X}|^2 \,
    |\mathcal{A}|^2 \, .
\end{equation}
The transmission coefficient was defined as follows
\begin{equation}
    \mathcal{T} =
    \frac{\omega - \omega_\text{c}}{k} \,
    |\text{t}_\text{i}|^2 \, ,
\end{equation}
where $\text{t}_\text{i}$ was defined in equation \eqref{eq:2.15} as the ratio of the transmitted wave to incident wave amplitude.
Taking the ratio of equations \eqref{eq:A.28} and \eqref{eq:A.24}, we find the following for the transmission coefficient
\begin{equation}\label{eq:A.30}
    \mathcal{T} =
    2 \pi \,
    \mathcal{N} \,
    \left|
    (r_+ k)^{\nu} \,
    (r_+ T)^{\nu}
    \right|^2
    \frac
    {| \Gamma( \frac{1}{2} +
    \nu - 2 i F  + i eQ) |^2}
    { \left| 1 + \mathcal{X} \right|^2 } \,
    2 \sinh 2 \pi F \, ,
\end{equation}
where we have rewritten $\delta r$ in terms of $T$ using equation \eqref{eq:2.5}. The overall normalization in this equation is given by
\begin{equation}
    \mathcal{N} =
    \frac{1}{2}
    \frac{1}{2 \pi}
    \frac{1}{\pi} \,
    \left|
    (4 \pi )^{\nu} \,
    2^{\nu} \,
    (-i)^{\nu} \,
    \frac
    {\Gamma(\frac{1}{2} + \nu-ieQ) \,
    \Gamma(\tfrac{1}{2} \!+\! \nu \!+\! i k r_+)}
    {\Gamma(2\nu) \,
    \Gamma(1 \!+\! 2\nu)}
    \right|^2
    e^{\pi k r_+} \, ,
\end{equation}
where we have pulled out a $2 \pi$ to cancel the same factor in the Hawking equation and a factor of $2$ to cancel the same in the statistical factor.

The emission spectrum is found using Hawking's formula
\begin{equation}
    \frac{d^2 \langle N \rangle}{d\omega \, dt} =
    \frac{1}{2 \pi} \,
    \frac
    {\mathcal{T}}
    {e^{(\omega - \omega_\text{c})/T} - 1} \, .
\end{equation}
After using the fact that the statistical factor can be rewritten as follows
\begin{equation}
    \frac{1}{e^{(\omega - \omega_\text{c})/T} - 1} =
    \frac{e^{-2 \pi F}}{2 \sinh 2 \pi F} \, ,
\end{equation}
Hawking's formula gives the following spectrum
\begin{equation}
    \frac{d^2 \langle N \rangle }{d\omega \, dt} =
    \mathcal{N} \,
    \left|
    (r_+ k)^{\nu} \,
    (r_+ T)^{\nu}
    \right|^2
    \frac
    {| \Gamma( \frac{1}{2} +
    \nu - 2 i F  + i eQ) |^2}
    { \left| 1 + \mathcal{X} \right|^2 } \,
    e^{- 2 \pi F} \, .
\end{equation}

So far, we have not specified whether the BF bound is satisfied or not.
When it is, we have $\nu \in \mathbb{R}$.
Then $\mathcal{X}$ can be rewritten as follows
\begin{equation}
    \mathcal{X} =
    e^{i \psi} \,
    (r_+ k)^{+ 2 \nu} \,
    \left(\frac{T}{\omega_*} \right)^{+ 2 \nu} \,
    \frac
    {\Gamma(\frac{1}{2} + \nu - 2 i F + i eQ)}
    {\Gamma(\frac{1}{2} - \nu - 2 i F + i eQ)} \, ,
\end{equation}
where the phase is collected into $\psi$
\begin{equation}
    \psi =
    - \pi \nu +
    \text{arg} \left[
    \frac
    {\Gamma(\frac{1}{2} + \nu - i eQ) \,
    \Gamma(\tfrac{1}{2} + \nu - i k r_+)}
    {\Gamma(\frac{1}{2} - \nu - i eQ) \,
    \Gamma(\tfrac{1}{2} - \nu - i k r_+)}
    \right] \, ,
\end{equation}
and the remaining constants into the following $\omega_*$ scale
\begin{equation}
    \frac{1}{\omega_*^{+ 2 \nu}}
    =
    (8 \pi)^{+ 2 \nu} \,
    \frac
    {\left|\Gamma(- 2 \nu)\right| \,
    \left|\Gamma(1 - 2 \nu)\right| \,
    \left|\Gamma(\frac{1}{2} + \nu - i eQ)\right| \,
    \left|\Gamma(\tfrac{1}{2} + \nu - i k r_+)\right|}
    {\Gamma(+ 2 \nu) \,
    \Gamma(1 + 2 \nu) \,
    \left|\Gamma(\frac{1}{2} - \nu - i eQ)\right| \,
    \left|\Gamma(\tfrac{1}{2} - \nu - i k r_+)\right|} \,
    r_+^{+ 2 \nu} \, .
\end{equation}

When the BF bound is violated, we have $\nu \in i \mathbb{R}$, so we make the replacement $\nu \to i \lambda$.
Then, $\mathcal{X}$ can be rewritten as follows
\begin{equation}
    \mathcal{X} =
    |\zeta| \,
    (r_+ k)^{+ 2 i \lambda} \,
    \left(\frac{T}{\omega_*} \right)^{+ 2 i \lambda} \,
    \frac
    {\Gamma(\frac{1}{2} + i \lambda - 2 i F + i eQ)}
    {\Gamma(\frac{1}{2} - i \lambda - 2 i F + i eQ)} \, ,
\end{equation}
where the modulus $|\zeta|$ is given by
\begin{equation}
    |\zeta| =
    \frac
    {\left|\Gamma(\frac{1}{2} + i \lambda - i eQ)\right| \,
    \left|\Gamma(\tfrac{1}{2} + i \lambda - i k r_+)\right|}
    {\left|\Gamma(\frac{1}{2} - i \lambda - i eQ)\right| \,
    \left|\Gamma(\tfrac{1}{2} - i \lambda - i k r_+)\right|} \,
    e^{+ \pi \lambda} \, ,
\end{equation}
and the remaining constants defined the following $\omega_*$ scale
\begin{equation}
    \frac{1}{\omega_*^{+ 2 i \lambda}} =
    (8 \pi)^{+ 2 i \lambda} \,
    e^{i \kappa} \,
    r_+^{+ 2 i \lambda} \, ,
\end{equation}
with
\begin{equation}
    \kappa =
    \text{arg} \left[
    \frac
    {\Gamma(- 2 i \lambda) \,
    \Gamma(1 - 2 i \lambda) \,
    \Gamma(\frac{1}{2} + i \lambda - i eQ) \,
    \Gamma(\tfrac{1}{2} + i \lambda - i k r_+)}
    {\Gamma(+ 2 i \lambda) \,
    \Gamma(1 + 2 i \lambda) \,
    \Gamma(\frac{1}{2} - i \lambda - i eQ) \,
    \Gamma(\tfrac{1}{2} - i \lambda - i k r_+)} \,
    \right] \, .
\end{equation}
Note the parallels between the two cases: when $\nu \in \mathbb{R}$, the frequency-independent part of $\mathcal{X}$ is written as a modulus which can be pulled into the scale $\omega_*$ times a phase, which cannot, and when $\nu = i \lambda \in i \mathbb{R}$, the exact opposite happens.

In subsections \ref{ss:spa} and \ref{ss:spb}, both the overall normalization $\mathcal{N}$ and the constants $\psi$ and $|\zeta|$ are further broken into pieces, for easier matching with the holographic calculation of the spectrum.

\subsection{\texorpdfstring{AdS\textsubscript{2}}{AdS2} equation and boundary correlators}\label{appss:AdS2}

The wave equation for a charged scalar field in AdS$_2$ is given by
\begin{equation}
    \left( D_a \, D^a -
    m_\text{e}^2 \, \right) \Phi =
    0 \, ,
    \qquad
    D_a =
    \nabla_a - i e A_a \, .
\end{equation}
with
\begin{equation}
    m_\text{e}^2 =
    m^2 + \frac{\ell (\ell + 1)}{L^2} \, .
\end{equation}
We search for solutions to this equation that take the following form
\begin{equation}
    \Phi(t,z) =
    e^{- i (\omega - \omega_\text{c} ) t} \,
    \phi_\omega(z) \,
    \qquad
    \omega_\text{c} =
    \frac{eQ}{r_+} \, .
\end{equation}
The function $\phi_\omega$ satisfies the following radial equation, which we write in the AdS$_2$ $z$ coordinate introduced in equation \eqref{eq:3.1}
\begin{equation}\label{eq:A.45}
    \frac{d}{dz}
    \left( h \frac{d R}{dz} \right) +
    \left[
    \frac{1}{h}
    \left( \omega_\text{e} -
    2 \pi T  e Q +
    \frac{e Q}{z} \right)^2 -
    \frac{m^2 L^2 + \ell (\ell + 1)}{z^2}
    \right]
    R = 0 \, .
\end{equation}
The following equation gives the $z$ coordinate written in terms of the $x$ coordinate used to define the near-horizon equation
\begin{equation}\label{eq:A.46}
    x =
    \frac{z_+ - z}{2 z} \, .
\end{equation}
Plugging into \eqref{eq:A.45} shows that it is just the near-horizon radial equation \eqref{eq:A.5}.
Therefore, solutions to this equation are just the functions defined in \eqref{eq:A.7}.

To find the retarded Green's function, the Son--Starinets prescription \cite{Son:2002sd} instructs us to find the solution that is ingoing at the horizon, which is the same boundary condition we used to define the Reissner--Nordstr\"om in-solution in equation \eqref{eq:A.19}.
Therefore, the AdS$_2$ solution is given by equation \eqref{eq:A.6} with $\mathcal{A}_+ = 0$ and $\mathcal{A}_- = \mathcal{A}$.
In subsection \ref{ss:thAdS2}, we defined the coefficients of the solution at the AdS$_2$ boundary with respect to the $z$ coordinate as follows
\begin{equation}
    \phi_\omega \sim
    \alpha_\omega \, z^{\frac{1}{2} - \nu} +
    \beta_\omega \, z^{\frac{1}{2} + \nu} \, .
\end{equation}
Using the asymptotic expansion of the near-horizon wave equation solution found in \eqref{eq:A.10} and the fact that $z$ and $x$ are related at the AdS$_2$ boundary as follows
\begin{equation}
    x \sim
    \frac{z_+}{2 z} =
    \frac{1}{4 \pi T z}\, ,
\end{equation}
we find the following for these two coefficients
\begin{equation}\label{eq:A.49}
    \begin{split}
        \alpha_\omega & =
        \frac{\Gamma(+ 2 \nu) \,
        \Gamma(1 - 2iF)}
        {\Gamma(\frac{1}{2} + \nu - i eQ) \,
        \Gamma(\frac{1}{2} + \nu - 2 i F + i eQ)} \,
        (4 \pi T)^{\frac{1}{2} - \nu} \,
        \mathcal{A} \, ,
        \\
        \beta_\omega & =
        \frac{\Gamma(- 2 \nu) \,
        \Gamma(1 - 2iF)}
        {\Gamma(\frac{1}{2} - \nu - i eQ) \,
        \Gamma(\frac{1}{2} - \nu - 2 i F + i eQ)} \,
        (4 \pi T)^{\frac{1}{2} + \nu} \,
        \mathcal{A} \, .
    \end{split}
\end{equation}
When $\nu \in \mathbb{R}$, taking the ratio gives the standard quantization Green's function $G_0$ written in equation \eqref{eq:3.37}.
When $\nu \in i \mathbb{R}$, we can replace $\nu \to i \lambda$ since equation \eqref{eq:A.49} is analytic in $\nu$.
This can then be used to find the quantity $\mathcal{G}$ written in equation \eqref{eq:4.13}, which is then used to calculate the Green's function of the boundary theory below the BF bound.
Thus we have
\begin{equation}\label{eq:A.50}
    G_0 =
    2 \nu \,
    \frac
    {\beta_\omega(\nu)}
    {\alpha_\omega(\nu)} \, ,
    \qquad
    \mathcal{G} =
    \frac
    {\beta_\omega(\nu \to i \lambda)}
    {\alpha_\omega(\nu \to i \lambda)} \, .
\end{equation}

\section{Definition and properties of correlators}\label{app:corr}

Let us define the correlators used throughout this work and derive some of their properties.
All correlators will be given in a thermal state with temperature $T = \frac{1}{\beta}$ unless stated otherwise.

Let us start in the time domain.
The greater and lesser Wightman correlators are given by
\begin{equation}
    W_+(t) =
    \langle \mathcal{O}(t) \, \mathcal{O}^\dagger(0) \rangle \, ,
    \qquad
    W_-(t) =
    \langle \mathcal{O}^\dagger(0) \, \mathcal{O}(t) \rangle \, .
\end{equation}
Then, the retarded and advanced correlators are given by
\begin{equation}\label{eq:B.2}
    G_\text{R}(t) =
    + i \theta(+t)
    \langle [\mathcal{O}(t), \mathcal{O}^\dagger(0)] \rangle \, ,
    \qquad
    G_\text{A}(t) =
    - i \theta(-t) \,
    \langle \left[
    \mathcal{O}(t), \mathcal{O}^\dagger(0)
    \right] \rangle \, .
\end{equation}

To transform to the frequency domain, we use the following Fourier transform convention
\begin{equation}
    G(\omega) =
    \int_{-\infty}^{+\infty} dt
    \, e^{i \omega t} \, G(t) \, ,
\end{equation}
which gives the frequency domain Wightman and Green's correlators $W_+(\omega)$, $W_-(\omega)$ and $G_\text{R}(\omega)$ .
Fourier transforming equation \eqref{eq:B.2} gives the following relationship
\begin{equation}\label{eq:B.4}
    G_R(\omega) =
    \int \frac{d\omega'}{2\pi} \,
    \frac{W_+(\omega') - W_-(\omega')}
    {\omega' - \omega - i\epsilon} \, .
\end{equation}
Let us define the spectral density in terms of the retarded correlator as follows
\begin{equation}
    \rho(\omega) =
    2 \,
    \text{Im} \, G_R(\omega) \, .
\end{equation}
Then, taking the imaginary part of equation \eqref{eq:B.4} and using the following identity 
\begin{equation}\label{eq:B.6}
    \frac{1}{x - i \epsilon} =
    \mathcal{P} \left( \frac{1}{x} \right) +
    i \pi \delta(x) \, ,
\end{equation}
gives the following formula for the density in terms of the Wightman correlators
\begin{equation}
    \rho(\omega) =
    W_+(\omega) - W_-(\omega) \, .
\end{equation}

We can also spectrally decompose these functions, i.e., expand them in their energy eigenbasis.
In the time domain, we find the following for the retarded correlator
\begin{equation}
    G_\text{R}(t) =
    \frac{i}{Z} \,
    \theta(t) \,
    \sum_{m,n} \,
    |\mathcal{O}_{mn}|^2 \,
    \left( e^{- \beta E_m} -
    e^{- \beta E_n} \right) \,
    e^{- i (E_n-E_m) t} \, .
\end{equation}
In the frequency domain, this reads
\begin{equation}\label{eq:B.9}
    G_\text{R}(\omega) =
    \frac{1}{Z} \,
    \sum_{m,n}
    \frac{|\mathcal{O}_{mn}|^2 \,
    \left( e^{- \beta E_m} -
    e^{- \beta E_n} \right)}
    {(E_n - E_m) - \omega - i \epsilon} \, .
\end{equation}
Taking the vacuum limit $\beta \to \infty$ of this equation gives
\begin{equation}
    G_\text{R}(\omega) =
    \sum_{m}
    \left[
    \frac
    {|\langle 0 | \mathcal{O}^\dagger | m \rangle|^2}
    {E_m - \omega - i \epsilon} +
    \frac
    {|\langle 0 | \mathcal{O} | m \rangle|^2}
    {E_m + \omega + i \epsilon}
    \right] \, .
\end{equation}
Then, the spectral density can be found from equation \eqref{eq:B.9} again using the $i \epsilon$ identity \eqref{eq:B.6}.
This results in
\begin{equation}
    \rho(\omega) =
    \frac{2 \pi}{Z} \,
    \sum_{m,n} \,
    |\mathcal{O}_{mn}|^2 \,
    \left( e^{- \beta E_m} -
    e^{- \beta E_m} \right) \,
    \delta\left(\omega - (E_n - E_m) \right) \, ,
\end{equation}
which can also be rewritten as follows
\begin{equation}\label{eq:B.12}
    \rho(\omega) =
    \frac{2 \pi}{Z} \,
    (1 - e^{- \beta \omega}) \,
    \sum_{m,n} \,
    |\mathcal{O}_{mn}|^2 \,
    e^{- \beta E_m} \,
    \delta\left(\omega - (E_n - E_m) \right) \, .
\end{equation}
Taking the vacuum limit of this equation gives
\begin{equation}\label{eq:B.13}
    \rho(\omega) =
    2 \pi \,
    \sum_{m} \,
    \left(
    |\langle 0 | \mathcal{O}^\dagger | m \rangle|^2 \,
    \delta\left(\omega - E_m \right) -
    |\langle 0 | \mathcal{O} | m \rangle|^2 \,
    \delta\left(\omega + E_m \right)
    \right) \, .
\end{equation}

In a thermal state, the Euclidean two-point function satisfies the KMS property, which in the time domain reads as follows
\begin{equation}
    G_\text{E}(\tau - \beta) =
    G_\text{E}(\tau) \, .
\end{equation}
When analytically continued to Lorentzian signature, this implies the following for the Wightman correlators
\begin{equation}
    W_-(t) = W_+(t-i\beta) \, .
\end{equation}

In the frequency domain, the KMS condition reads
\begin{equation}
    W_-(\omega) =
    e^{-\beta \omega} \, W_+(\omega) \, .
\end{equation}
This can be used to express the spectral density in terms either Wightman correlator as follows
\begin{equation}
    \rho(\omega) =
    \left( 1 - e^{- \beta \omega} \right) \,
    W_+(\omega) \, .
\end{equation}
Or the inverse, 
\begin{equation}\label{eq:B.18}
    W_-(\omega) =
    \frac{\rho(\omega)}{e^{\beta \omega} - 1} \, ,
    \qquad
    W_+(\omega) =
    \frac{\rho(\omega)}{1 - e^{- \beta \omega}} \, .
\end{equation}

Finally we note that equation \eqref{eq:B.12} implies the following property
\begin{equation}
    \omega \, \rho(\omega) \geq 0 \, .
\end{equation}
In the main text, this equation also includes $\omega_\text{c}$ which comes from a different choice of ensemble where a chemical potential is present, giving the additional shift of $\omega_\text{c} = e \mu $, $\mu$ given in \eqref{eq:2.5}.

\section{Far region quantum field theory}\label{app:farqft}

In the full four-dimensional spacetime, the charged scalar wave equation has two independent solutions per frequency, which we can take to be the up- and in-solutions defined in equation \eqref{eq:2.14}.
A quantum field theory can then be obtained from these solutions through standard canonical quantization.
Alternatively, if spacetime is broken up into a near-horizon region and a far region, then a separate quantum theory has to be defined in the far region as we did for the near region.
The solutions of the far region wave equation are the same up- and in-solutions as before, but now an additional constraint must be imposed on these solutions, which is the exact same vanishing flux condition at the timelike boundary that we imposed in the near-horizon region to obtain a unitary theory.
This constraint reduces the number of solutions per frequency from two to one.
Above the BF bound, the in-solution automatically satisfies this constraint as its transmission through the timelike boundary is nearly zero. This can be seen from equation \eqref{eq:A.22}, which implies $ \mathcal{B}_+ \gg \mathcal{B}_- $.
Therefore, the quantum field in the far region is obtained by applying canonical quantization just to the in-solution.
The quantum field operator can thus be written as follows
\begin{equation}\label{eq:C.1}
    \hat{\phi}(t,r,\theta,\phi) =
    \sum_{\omega, \ell, m_\ell}
    \hat{a}_{\omega \ell m_\ell} \,
    e^{i \omega t} \,
    R_{\omega \ell}(r) \,
    Y_{\ell m_\ell}(\theta, \phi) \, ,
\end{equation}
where $R_{\omega \ell}(r)$ is the radial wavefunction of the in-solution with the $\mathcal{B}_-$ term ignored, which causes it to have exactly zero transmission through the boundary.
Just like the near-horizon region, this gives a closed quantum system, until it is coupled.

To define the far-field operator $J$, which is at the same time the source in the AdS$_2$ boundary theory, we first need to evaluate the far-field operator \eqref{eq:C.1} at the boundary between the near and far regions and then we need to strip off the radial dependence as follows
\begin{equation}
    \lim_{z \to 0} \,
    z^{\nu - \frac{1}{2}} \,
    \hat{\phi}(t,\theta,\phi) =
    \sum_{\omega, \ell, m_\ell}
    \hat{a}_{\omega \ell m_\ell} \,
    e^{i \omega t} \,
    \tilde{R}_{\omega \ell} \,
    Y_{\ell m_\ell}(\theta, \phi) \, ,
\end{equation}
where the radial wavefunction is now given by
\begin{equation}\label{eq:C.2}
    \tilde{R}_{\omega \ell} =
    z^{\nu - \frac{1}{2}} \,
    R_{\omega \ell} (r \to
    r_{\text{near-far cut-off}} ) \, .
\end{equation}
To get the operator $J$, we also need to dimensionally reduce on the $\mathcal{S}^2$ factor which exists because we are at the boundary between the near and far regions, where the spacetime is the near-horizon AdS$_2 \times \mathcal{S}^2$.
This has the effect of removing the spherical harmonic in \eqref{eq:C.1} and introducing an additional factor of $r_+$.
Using the relationship between $y$ and $z$ through $x$ \eqref{eq:A.46} at the boundary between the near and far regions
\begin{equation}
    y \sim
    \frac{r_+^2}{z}\, ,
\end{equation}
and the asymptotic expansion of the far solution \eqref{eq:A.15} at this boundary, we find the following
\begin{equation}
    J =
    \mathcal{B}_+ \,
    r_+^{2 \nu} \,
    a_{\omega \ell m_\ell} \,
    e^{i \omega t} \, .
\end{equation}

Next, we need to determine the constant $\mathcal{B}_+$.
To do so, we need to normalize the in-solution such that it satisfies equation \eqref{eq:2.14}.
This means that the incident wave amplitudes must equal to the amplitude given in that equation, which is $\frac{1}{\sqrt{4 \pi k}}$.
The incident wave amplitude was found in equation \eqref{eq:A.17}.
After setting $\mathcal{B}_- = 0$ in that equation, we have the following condition
\begin{equation}
    \mathcal{B}_+ \,
    \frac{\Gamma(1 + 2 \nu)}
    {\Gamma(\tfrac{1}{2} + \nu - i k r_+)} \,
    (- 2 i k)^{- \frac{1}{2} - \nu - i k r_+} =
    \frac{1}{\sqrt{4 \pi k}} \, ,
\end{equation}
which can be used to calculate $\mathcal{B}_+$.
This equation gives the following
\begin{equation}
    \mathcal{B}_+
    =
    \frac{1}{\sqrt{4 \pi k}} \,
    \frac{\Gamma(\tfrac{1}{2} + \nu - i k r_+)}
    {\Gamma(1 + 2 \nu)} \,
    (- 2 i k)^{+ \frac{1}{2} + \nu + i k r_+} \, .
\end{equation}
Plugging back into $J$ we find
\begin{equation}
    J =
    r_+^{2 \nu}
    \frac{1}{\sqrt{4 \pi k}} \,
    \frac{\Gamma(\tfrac{1}{2} + \nu - i k r_+)}
    {\Gamma(1 + 2 \nu)} \,
    (- 2 i k)^{+ \frac{1}{2} + \nu + i k r_+} \,
    a_{\omega \ell m_\ell} \,
    e^{i \omega t} \, .
\end{equation}
Note that the exact normalization of this operator followed from equation \eqref{eq:C.2} which is deteremined by the exact normalization of the boundary theory operator $\mathcal{O}$.
If one is rescaled, the other one is too, but inversely.

This operator can now be used to calculate the far field vacuum spectral density, which through equation \eqref{eq:B.13} can be written in terms of the following matrix element
\begin{equation}
    \rho_\text{rad} =
    2 \pi \,
    |\langle \omega | \hat{J}_0 | 0 \rangle |^2 \, .
\end{equation}
The fact that the in-solution is canonically normalized implies that this matrix element evaluated on the creation operator gives one.
Therefore, we have
\begin{equation}
    \rho_\text{rad} =
    2^{2 \nu} \,
    \frac{| \Gamma(\tfrac{1}{2} + \nu - i k r_+) |^2}
    {| \Gamma(1 + 2 \nu) |^2} \,
     e^{ \pi k r_+} \,
    r_+^{2 \nu} \,
    (r_+ k)^{2 \nu} \, ,
\end{equation}
which can be written in terms of the $\mathcal{N}_2$ constant \eqref{eq:2.24} as follows
\begin{equation}
    \rho_\text{rad} =
    2 \pi \,
    \mathcal{N}_2 \,
    (r_+ k)^{2 \nu} \,
    r_+^{2 \nu - 2} \, .
\end{equation}

Let us discuss how the same procedure would be performed below the BF bound.
The far region wave equation would still have the two up- and in-solutions, but with $\nu \to i \lambda$.
As a result, it is no longer the case that $\mathcal{B}_+ \gg \mathcal{B}_-$ and neither solution has a small transmission coefficient through the boundary between the near and far regions.
Thus, the vanishing flux constraint would have to be applied at the boundary, which would give one solution that is a linear combination of the up- and in-solutions, without either of them dominating.
This completely parallels the procedure used to define the bulk theory in the near-horizon region.
Once that linear combination is found, the field can be quantized.
Then, the operator $J$ would be defined as we just did above the BF bound, i.e., by evaluating the resulting radial wavefunction at the boundary between the near and far regions.

The main technical steps in this procedure would be determining the up-solution using equation \eqref{eq:A.23},
and then determining the linear combination of the up- and in-solutions with zero transmission at the boundary,
which amounts to tedious linear algebra and thus should be doable.
We believe that it would exactly result in the retarded Green's function, spectral density, and radiation $\eta$ factor that was used in subsection \ref{ss:resumb}.
%


%
\bibliographystyle{JHEP}
\bibliography{evapIIb}

\end{document}